\documentclass[11pt,letterpaper]{article}
\usepackage[T1]{fontenc}
\usepackage[letterpaper,left=1.10in,right=1.10in,top=1.10in,bottom=1.05in,headheight=15pt,headsep=15pt,footskip=28pt]{geometry}
\usepackage{amsmath,amsthm}
\usepackage{newtxtext,newtxmath}
\usepackage[scaled=.94]{inconsolata}
\usepackage{microtype,booktabs,enumitem,xcolor,tikz,fancyhdr}
\usetikzlibrary{arrows.meta,positioning,calc}
\definecolor{ink}{HTML}{15374C}
\definecolor{teal}{HTML}{00645D}
\definecolor{rust}{HTML}{913712}
\usepackage[colorlinks=true,linkcolor=ink,citecolor=teal,urlcolor=teal,
 pdftitle={Many Futures, One Fate? Agreement on Boundedness for Nonnegative Integer Matrices},
 pdfauthor={Rui Tang and Yichi Zhang},pdfsubject={Agreement of outcomes along infinite trajectories}]{hyperref}
\usepackage{bookmark}
\ifdefined\pdfglyphtounicode
\pdfglyphtounicode{parenleftbig}{0028}
\pdfglyphtounicode{parenrightbig}{0029}
\pdfglyphtounicode{parenleftBig}{0028}
\pdfglyphtounicode{parenrightBig}{0029}
\pdfglyphtounicode{summationtext}{2211}
\pdfglyphtounicode{summationdisplay}{2211}
\pdfglyphtounicode{uniondisplay}{22C3}
\pdfglyphtounicode{intersectiondisplay}{22C2}
\pdfglyphtounicode{producttext}{220F}
\pdfglyphtounicode{productdisplay}{220F}
\fi
\setlist{leftmargin=1.8em,itemsep=2pt,parsep=0pt,topsep=4pt}
\newtheorem{theorem}{Theorem}
\newtheorem{lemma}[theorem]{Lemma}
\newtheorem{locallemma}{Lemma}[theorem]
\newtheorem{proposition}[theorem]{Proposition}
\newtheorem{corollary}[theorem]{Corollary}
\theoremstyle{definition}
\newtheorem{definition}[theorem]{Definition}
\newcommand{\N}{\mathbb N}
\newcommand{\Z}{\mathbb Z}

\newcommand{\A}{\mathcal A}

\newcommand{\size}[1]{\lVert #1\rVert_1}
\newcommand{\supp}{\operatorname{supp}}

\newcommand{\doi}[1]{\href{https://doi.org/#1}{doi:\nolinkurl{#1}}}
\newcommand{\arx}[1]{\href{https://arxiv.org/abs/#1}{arXiv:#1}}
\title{\vspace{3em}\bfseries\color{ink} {\LARGE Many Futures, One Fate?}\\[3pt]{\large Agreement on Boundedness for Nonnegative Integer Matrices}}

\author{Rui Tang\\[-1pt]{\normalsize OpenAsk}\and Yichi Zhang\\[-1pt]{\normalsize Stern School of Business,}\\[-1pt]{\normalsize New York University}}\date{}
\usepackage[scaled=.93]{helvet}
\definecolor{sea}{HTML}{00786F}
\definecolor{coral}{HTML}{BA472A}
\definecolor{slate}{HTML}{496277}
\definecolor{ice}{HTML}{EAF0F4}
\definecolor{pale}{HTML}{F3F6F8}
\definecolor{mint}{HTML}{D9EFEA}
\definecolor{peach}{HTML}{FBE7DD}
\tikzset{ed/.style={x=1cm,y=1cm,>=Stealth,every node/.style={font=\sffamily\small,text=ink,inner sep=1.5pt}},
head/.style={font=\sffamily\bfseries\large,anchor=west},
sub/.style={font=\sffamily\bfseries\small,anchor=west},
sm/.style={font=\sffamily\footnotesize,text=slate},
big/.style={font=\sffamily\bfseries\Large},rail/.style={draw=slate!24,line width=.45pt}}
\renewenvironment{abstract}{%
  \begin{center}\begin{minipage}{.88\linewidth}
  {\centering\large\bfseries\color{ink}Abstract\par}\medskip
  \linespread{1.09}\selectfont\setlength{\parskip}{.62em}
}{\par\end{minipage}\end{center}}
\begin{document}
\thispagestyle{empty}\maketitle\thispagestyle{empty}
\vspace{-1em}
\begin{abstract}
Can the same initial population stay bounded under one schedule and grow without bound under another? We identify a setting in which deciding whether such a population exists takes $\Theta(n\log n)$ experiments, while learning to predict every finite experiment takes $\Theta(n^2)$.

Two hidden binary matrices specify how each of $n$ types reproduces under two commands. An experiment chooses an initial population, a command sequence and a threshold. The only reply is whether the final population reaches that threshold.

Suppose each item produces between one and $k$ successors of distinct types, where $2\le k\le n$, and each type can grow without bound under some schedule. Deciding whether the choice of schedule ever changes boundedness takes $\Theta(n\log n)$ randomized queries for every $k$. Predicting all finite population totals takes $\Theta(nk\log(1+n/k))$, giving the quadratic cost at $k=n$.

The key is that a bounded run eventually stops splitting. Under the growth assumption, two schedules disagree for some start exactly when a single item can follow a cycle without splitting. We detect such a cycle in polynomial time by grouping types according to when and how they first split. Both lower bounds hold even if one command is known and repeating it forces unbounded growth from every nonempty start.

Allowing just one matrix column to be zero, with no growth assumption, makes both tasks cost $\Theta(nk\log(1+n/k))$ in the worst case. All bounds allow error at most $1/3$ on each input.
\end{abstract}
\clearpage

\section{When does the schedule matter?}\label{intro}
Two commands, $a$ and $b$, act on two types of items, $P$ and $D$. Each command replaces every item simultaneously. The two systems below differ only in what $b$ does to $D$.
\begin{center}
\begin{tikzpicture}[ed]
\foreach \x/\titletext in {0/System I,7.45/System II}{
  \begin{scope}[shift={(\x,0)}]
  \fill[ice,rounded corners=3pt] (0,0) rectangle (6.9,-.7);
  \node[sub] at (.25,-.35) {\titletext};
  \node at (3.1,-.35) {$a$};
  \node at (5.55,-.35) {$b$};
  \node at (.83,-1.05) {$P$};
  \node at (.83,-1.74) {$D$};
  \node at (3.1,-1.05) {$D$};
  \node at (3.1,-1.74) {$P+D$};
  \node at (5.55,-1.05) {$P+D$};
  \draw[rail] (0,-1.4)--(6.9,-1.4);
  \end{scope}
}
\fill[peach,rounded corners=2pt] (4.37,-1.45) rectangle (6.73,-2.04);
\node[text=rust] at (5.55,-1.74) {$P+D$};
\fill[mint,rounded corners=2pt] (11.82,-1.45) rectangle (14.18,-2.04);
\node[text=sea] at (13,-1.74) {$P$};
\end{tikzpicture}
\end{center}

Start with one $P$. Repeating $a$ forever or repeating $b$ forever gives unbounded growth in both systems. In System I every item has at least two descendants after any two commands. In System II, alternating the commands keeps exactly one item forever.
\[
             P\xrightarrow{a}D\xrightarrow{b}P\xrightarrow{a}D\xrightarrow{b}\cdots .
\]
Imagine that $a$ is a known command and $b$ is a proposed addition whose behavior can only be probed. Repeating $a$ guarantees growth from any nonempty start. Can mixing in $b$ prevent growth? In the example it suffices to follow transitions that preserve a single item. We ask how much information this saves, even when both commands are hidden.

\paragraph{Agreement.}
A population $x\in\N^n$ gives the multiplicity of each type, with $0\in\N$. A command $a$ applies a nonnegative integer matrix $M_a$ whose column $i$ gives the successors of one item of type $i$. Every command in a finite nonempty alphabet $\A$ is always available. For an infinite schedule $\alpha=a_0a_1\cdots$ put
\[
 x_0=x,\qquad x_{t+1}=M_{a_t}x_t,\qquad
 Y(x,\alpha)=\mathbf1\{\sup_{t\ge0}\size{x_t}<\infty\},
 \quad \size{x}=\textstyle\sum_i |x_i|.
\]
\begin{definition}[Agreement]\label{def:fate}
A start $x$ is \emph{sensitive} if two schedules give different values of $Y(x,\alpha)$. Otherwise its trajectories \emph{agree}. A system has \emph{global agreement}, or is \emph{invariant}, if no start is sensitive. Different starts may have different common verdicts.
\end{definition}

\paragraph{What the tester sees.}
The hidden tables are two $n\times n$ matrices with entries in $\{0,1\}$. The tester knows $n$, the type labels and the column bounds. It may choose each test using earlier replies. Each experiment starts from a fresh $x$, applies a finite word $w$ and makes one comparison at a chosen integer threshold $h\ge1$.
\[
                    \mathbf1\{\size{M_wx}\ge h\},\qquad M_{uv}=M_vM_u.
\]
Here $e_i$ denotes one item of type $i$. In an automaton with every state final, $\size{M_we_i}$ counts paths labelled $w$ from $i$. A \emph{binary start} pools a chosen set of states, one copy each. A reset lets the tester probe even a state that no command sequence reaches from a designated start. This access matters. Section~\ref{sec:contrast} explains what happens when every test must begin at the same state.

\emph{Decision} asks for global agreement. \emph{Recovery} asks for one table predicting every finite total $\size{M_wx}$ simultaneously. Such a table fixes the verdict for every infinite schedule because it gives every prefix total. The original matrices need not be identifiable. For instance, all permutation matrices preserve totals.

\clearpage
\section{The cost of checking one property}
We count adaptive queries in the worst case with error at most $1/3$ on each input. For the query bounds, $2\le k\le n$ bounds the number of ones per column. A zero column deletes an item. A system without deletions is \emph{persistent}. A type is \emph{live} if some schedule gives unbounded growth from one item of that type. The witnessing schedules may differ between types.

\begin{center}
\begin{tabular}{@{}lcc@{}}
\toprule
Promise on the hidden system & Decision & Recovery\\
\midrule
One zero column, no growth promise & $\Theta(Q)$ & $\Theta(Q)$\\
Persistent, every type live & $\Theta(n\log n)$ & $\Theta(Q)$\\
Persistent, no growth promise & $\Theta(F(n,k))$ & $\Theta(Q)$\\
\bottomrule
\end{tabular}
\end{center}
Here $Q=nk\log(1+n/k)$ and $F(n,k)$ is the query cost of testing whether the two persistent matrices generate a finite monoid. At $k=n$, the middle row gives a separation between $n\log n$ and $n^2$. For fixed $k$ all entries have order $n\log n$. The rows describe distinct promises. A zero column in an all-live system would immediately witness disagreement at the deleted type.

\begin{theorem}[One deletion suffices]\label{thm:ip}
For two binary matrices with at most $k$ ones per column, decision and recovery each cost $\Theta(Q)$ randomized queries, even with exactly one zero column. The lower bound permits arbitrary initial multiplicities and word lengths.
\end{theorem}
\begin{theorem}[Recovery with binary starts]\label{thm:fast}
For the full class in Theorem~\ref{thm:ip}, $O(Q)$ adaptive threshold queries suffice for randomized recovery. The learner uses binary starts and words of length at most $n$. It runs in polynomial time for fixed $k$ and in $2^{O(n)}$ time for general $k$.
\end{theorem}

\begin{theorem}[Separation when every type is live]\label{thm:equiv}
For two persistent binary matrices with at most $k$ ones per column, suppose every type is live. The randomized query costs are
\[
 \text{decision}\quad \Theta(n\log n)\qquad
 \text{recovery}\quad\Theta(nk\log(1+n/k)).
\]
Decision takes polynomial time for all $k$, using binary starts and words of length at most $n$. Both lower bounds allow unrestricted experiments.

Without the liveness promise, decision costs $\Theta(F(n,k))$ queries uniformly in $k$. This equivalence allows unrestricted starts and words. The longest additional test in the reduction has length $n(k^{n+1}+1)+1$.
\end{theorem}

\paragraph{Why the costs differ.}
Call a transition \emph{unary} if its column has a single successor. In a persistent system with every type live,
\[
 \boxed{\text{global agreement}\quad\Longleftrightarrow\quad
        \text{the graph of unary transitions has no directed cycle}.}
\]
A cycle keeps a single item alive forever without splitting. Liveness supplies a growing schedule from the same type. Without a cycle, every lineage splits within $n$ steps. Persistence then forces every nonempty population to at least double in each block of $n$ steps.

The tester sees no edges, and a split in one lineage can mask what happens in another. Sections~\ref{sec:unary} and~\ref{sec:fast} detect a cycle using only threshold replies. Sections~\ref{app:live-lower} and~\ref{sec:contrast} prove the two all-live lower bounds even in the opening scenario where the tester already knows one command that guarantees growth.

\clearpage
\section{How to detect a cycle without learning the edges}\label{sec:unary}
For each input word we ask when the first split occurs and how many children it produces. We group types with the same answers to these questions. Each unary edge then needs only a destination class.

\begin{lemma}[Testing for a unary cycle]\label{lem:unary}
Let $P$ be a specified set closed under unary transitions in a persistent system. With error at most $1/3$, we can test for a unary cycle in $P$ in polynomial time using $O(n\log n)$ threshold queries, binary starts and words of length at most $n$.
\end{lemma}
\begin{proof}
Learn the $2n$ column sizes by binary search in $[1,k]$. For each unary column in $P$ keep a list of candidate successors, initially $P$. Take $P$ to be all types for the all-live case. An empty $P$ contains no cycle.

\paragraph{What a row records.}
Set $g_\epsilon=\mathbf1$. For a nonempty word $w$, let $g_w(i)$ be zero if an item from $i$ splits on a proper prefix of $w$, and the actual final total otherwise. A value of one means it never split. In System II on page~\pageref{intro}, $g_{ab}(P)=1$, $g_{aa}(P)=2$ and $g_{ba}(P)=0$. The last value records an earlier split even though the actual total is positive. For $w\ne\epsilon$,
\[
  g_{aw}(i)=
  \begin{cases}
    g_w(j) & \text{if $a$ sends $i$ to $j$ alone},\\
    0 & \text{if $a$ splits $i$}.
  \end{cases}
\]
Let $\mathcal P_t$ group the types in $P$ by all rows of length at most $t$. Retain a row only when it separates two types still together. The one-letter sizes give $\mathcal P_1$. We store only separating rows, but the resulting classes are the same as if we had stored every row.

\paragraph{How to query a row that contains artificial zeros.}
At the start of stage $t\ge1$, every successor list lies in a single class of $\mathcal P_{t-1}$. This holds initially since $\mathcal P_0$ has one class. For each newly retained $g_w$ of length $t$, learn both extensions $g_{aw}$. Write $w=ub$. The crucial identity is
\[
                 g_w(j)=0 \quad\Longleftrightarrow\quad g_u(j)\ne1 .
\]
The right side is constant on each list because $|u|=t-1$, even if $g_u$ was discarded. So the known row $g_w$ is either zero everywhere on the list or positive everywhere. In the first case record zero and omit the source. In the second case every candidate stays single up to the last step of $w$. A binary start on any subset of these sources therefore tests their true sum in $g_{aw}$. We can now use the row learner of Section~\ref{sec:fast}.

\paragraph{Closing the partition.}
For each extension $g_{aw}$, keep in the list for a unary transition $(i,a)$ exactly those candidates $j$ with $g_w(j)=g_{aw}(i)$. Once both letters have been processed for every retained row of length $t$, each list agrees on all retained rows through length $t$ and hence lies in a single class of $\mathcal P_t$.

Refining the old partition with these extensions gives exactly $\mathcal P_{t+1}$. A pair still together agrees on column sizes. For each unary letter its two successors agree on every retained row through $t$, hence on every row through $t$. Splitting letters give zero on longer words. Conversely, every row used has length at most $t+1$.

If $\mathcal P_{t+1}=\mathcal P_t$, each unary letter sends a class to a well-defined class. The labels of a quotient cycle can therefore be followed indefinitely from any member of its first class. Finiteness gives a cycle in $P$. Conversely a cycle in $P$ projects to a closed walk. Each retained row strictly increases the number of classes, so there are at most $n-1$ such rows, $2(n-1)$ extensions and no word longer than $n$. Section~\ref{sec:fast} learns these extensions for $O(n\log n)$ queries in total.
\end{proof}
\clearpage
\section{One learner for both tasks}\label{sec:fast}\label{sec:finite}
Testing for a unary cycle requires at most $2n$ lists of possible \emph{successors}, each of size at most $n$. Recovery uses $2n$ lists of possible \emph{columns}, each of size
\[
                  D=\sum_{j=0}^k\binom nj,\qquad
                  \log D=\Theta(k\log(1+n/k)).
\]
The estimate follows from $D\le(en/k)^k$ and the term of index $\min(k,\lfloor n/2\rfloor)$. We bound the total cost by charging each reduction in a list to its decrease in log size. The same lists survive from one row to the next, so a separate charge for every row would overcount.

\paragraph{The rows for recovery.}
Put $r_w=\mathbf1^{\mathsf T} M_w$. Starting with $r_\epsilon=\mathbf1^{\mathsf T}$, extend each accepted row $r_w$ to both $r_{aw}=r_wM_a$. Accept a row if it increases the rational span, as in weighted automata equivalence~\cite{kiefer}. The $j$th accepted row has length at most $j-1$, so we learn at most $2n$ extensions of length at most $n$.

For each command and source type start with all $D$ possible columns. A candidate $c$ predicts $r_wc$ at its position in the extension. On completing $r_{aw}$, filter only the lists for $a$ to candidates giving the learned values, even if the row is dependent. Only independent rows enter the extension queue. Write $V$ for the matrix of accepted rows and $W_a$ for their extensions. Any choice from the remaining lists satisfies $VM_a=W_a$. Thus all choices act identically on this invariant row span and, by induction from $r_\epsilon$, give the same $r_w$ for every word. The extensions of $r_\epsilon$ fix the column sizes, so any choice preserves the column promises. This proves that correct rows suffice.

\paragraph{The price of a prediction.}
Let $d=n$ for Lemma~\ref{lem:unary} and $d=D$ for recovery. Put
$K=\lceil 2n\log_2 d\rceil$ and $R=\lceil\log_2(6K)\rceil$. A trial compares a subset sum to a prediction $v$ by querying thresholds $v$ (if positive) and $v+1$. An empty draw counts as one trial with no query.

For cycle detection a candidate successor $j$ predicts $g_w(j)$ in the extension. For either task take the multiset of predictions at each position. While no value has a strict majority, test the upper median on this position alone. Retain only the candidates predicting the observed relation to the median (less, equal or greater). Each of the three outcomes leaves at most half the list. Then predict the majority value $g_i$. Let $\eta_i<1/2$ be the fraction of candidates disagreeing and set $w_i=\eta_i$. A zero weight settles the entry. These weights describe the lists. We assume no distribution on the true columns.

\paragraph{Finding a wrong sum.}
The predicted and actual rows $(3,4,2)$ and $(4,3,2)$ have equal totals. A random subset separates them if it includes exactly one of the first two positions. We use this test with two stopping rules.
\begin{itemize}
\item If $\sum_i w_i>1$, add positions with positive weight to $S$ until its weight first reaches $1/2$. It has weight at most one. Try two independent uniform subsets of $S$. If both match, halve the weights in $S$ and keep the lists unchanged.
\item Otherwise take all positions of positive weight as $S$. Try up to $R$ fresh uniform subsets. After $R$ matches complete the row and filter the current command's lists. If $S$ is empty, complete it immediately.
\end{itemize}
In both cases a mismatch gives a subset of weight at most one containing a mistake. Locate one such mistake, update its list and repeat until the row is complete. All subset draws use fresh fair bits, one per position.

\clearpage
\subsection{Why the search cost adds up to only \texorpdfstring{$O(K)$}{O(K)}}
\paragraph{Locating the mistake.}
Give each member of the mismatching subset a binary prefix code of length $\ell_i=\lceil\log_2(1/w_i)\rceil$. Since $\sum_i2^{-\ell_i}\le1$, consecutive dyadic intervals of widths $2^{-\ell_i}$ in increasing order of code length fit in $[0,1)$. At each fork test the left sum. If it matches, the right sum must be wrong. Within $\ell_i$ trials we reach a wrong prediction $i$. Discard its majority, repeat the median step if necessary and reset just that weight.

\paragraph{Counting trials.}
Fix the input. First analyze an ideal run that continues a small-weight round on a wrong row until a mismatch, even past $R$ trials. A small-weight round with correct predictions takes at most $R$ trials and completes the row. Every list retains the true candidate. Between list reductions, each pair of matches in a large-weight round removes at least $1/4$ of total weight. In a small-weight round on a wrong row, fix all inclusion bits except one wrong entry. At most one value of its bit gives equality. Thus the ideal run terminates almost surely.

Charge a list reduction from $s$ to $s'$ the amount $\log_2(s/s')$. These charges telescope to at most $K$. A median trial costs at least one unit. Removing a wrong prediction costs $\log_2(1/\eta_i)>1$, and keeping a correct one at row completion costs $-\log_2(1-\eta_i)\ge \eta_i$. Hence all assigned weights sum to at most $K$. There are at most $4K$ halving rounds and $K$ correcting rounds.

\paragraph{Why two trials suffice for a large round.}
After $h_i$ halvings since the last assignment, locating $i$ costs at most $\log_2(1/\eta_i)+1+h_i$ trials. The first two terms sum to at most $2K$ over corrections. Each extra trial charges a prior halving of that wrong entry, at most once. Condition on the history just before a large round with $t>0$ wrong entries in $S$. Complement the inclusion bits for negative errors. A matching sum now picks a subset of positive magnitudes of a fixed sum. Such subsets form an antichain. A uniform maximal chain meets it at most once and contains a given $j$-set with probability $1/\binom tj$. Hence
\[
    \Pr(\text{both sums match}\mid\text{history})
    \le\left(2^{-t}\binom t{\lfloor t/2\rfloor}\right)^2\le1/t .
\]
For $t=2j$ the square of $\prod_{a=1}^j(2a-1)/(2a)$ is at most $1/(2j+1)$ by induction. For $2j-1$ the central mass is the same. Thus each of at most $5K$ large rounds halves at most one wrong entry in conditional expectation, counting an absent round or $t=0$ as zero.

\paragraph{From expected to worst-case cost.}
Each wrong small round costs at most two trials in expectation and exceeds $R$ with probability at most $2^{-R}$. At most $K$ such rounds occur since each locates a mistake. At most $2n$ small rounds complete a row. Adding medians, large rounds, correct and wrong small rounds, and the two location charges gives
\[
                 K+10K+2nR+2K+2K+5K=20K+2nR.
\]
Cap the real run at six times this quantity. With shared coins, Markov's inequality bounds overflow in the ideal run by $1/6$. The probability of a first premature acceptance is at most $K2^{-R}\le1/6$ by the conditional bounds. Otherwise both runs agree. Since $nR=O(K)$, the query count is $O(K)$. Taking $d=n$ gives Lemma~\ref{lem:unary}. Taking $d=D$ gives the recovery bound in Theorem~\ref{thm:fast}. Appendix~\ref{app:costs} gives implementation details, including aborts on inconsistent data.
\clearpage
\section{Why finding one cycle costs \texorpdfstring{$\Omega(n\log n)$}{Omega(n log n)}}\label{app:live-lower}
The learner uses $O(n\log n)$ bits to determine successor classes. Can a tester save most of those bits by asking only whether a cycle exists? In our family, changing one transition closes a cycle. A single experiment can probe every entrance with a different multiplicity at each. The challenge is to choose a threshold that detects the change.

\begin{lemma}[Decision when every type is live]\label{lem:live-lower}
Two persistent binary matrices with one or two ones per column and
all types live require $\Omega(n\log n)$ adaptive randomized threshold
queries to decide global agreement. The lower bound allows arbitrary
initial multiplicities and arbitrary finite words.
\end{lemma}

\paragraph{Two ways to detect a change.}
A permutation assigns each leaf of a tree a label. A test offers a pair $(p,s)$ to many leaves, but only the matching leaf can close the cycle. Each item at a leaf with the wrong first half contributes the same unknown count, indexed by $s$. The tester must either pin down this count or give the matching leaf more weight than all leaves with a wrong first half combined. Success in the second case reveals first halves of the permutation.

\paragraph{The tables.}
Take $a\ge1$, $r=2^a$, $m=r^2$ and $T=ar+6>4a+2$. Identify
$[r]_0=\{0,\ldots,r-1\}$ with the $a$-bit strings. Label the $m$
leaves of a binary address tree by a permutation
$X_i=(p_i,s_i)$ of $[r]_0^2$. Independently choose digits $d_{sj}\in[r]_0$
and set
\[
 Z_s=\sum_{j=0}^{r-1}d_{sj}r^j,\qquad D=\sum_{j=0}^{r-1}r^{j+1}.
\]
All states, including unused checkers, are present in every table and
their names are fixed independently of the permutation and digits.

Write $c(x)$ for the code replacing each bit $b$ by $1b$. From the root,
$c(i)$ reads the $2a$-bit address $i$ in $4a$ steps. At a leaf the next block offers the label $(p,s)$. The runs of ones and zeros align the checks even for items that start inside the tree.
\[
        1\ c(p)\ 1^a\ c(s)\ \underbrace{1}_{\text{marker}}\ 0^T\ 1 .
\]
There are two doubling states $R,C$, each producing $R+C$ on either bit.
Unless specified, transitions are unary and any invalid input goes to $R$.

\begin{center}
\begin{tikzpicture}[ed]
\fill[ice,rounded corners=3pt] (0,0) rectangle (14.3,-.72);
\node[head,anchor=west] at (.2,-.36) {At leaf $i$};
\node[sub,anchor=west] at (3.9,-.36) {Action};
\node[sub,anchor=west] at (9.3,-.36) {After the last bit};
\foreach \y/\col in {-1.21/mint,-2.13/pale,-3.05/peach}{
\fill[\col,rounded corners=2pt] (0,\y+.4) rectangle (14.3,\y-.4);}
\node[anchor=west] at (.2,-1.21) {$X_i=(p,s)$};
\node[anchor=west] at (3.9,-1.21) {Stay single throughout};
\node[anchor=west] at (9.3,-1.21) {$R$ or return to the root};
\node[anchor=west] at (.2,-2.13) {$p_i=p,\ s_i\ne s$};
\node[anchor=west] at (3.9,-2.13) {Enter $R$ at first wrong bit};
\node[anchor=west] at (9.3,-2.13) {Known given $X$};
\node[anchor=west] at (.2,-3.05) {$p_i\ne p$};
\node[anchor=west] at (3.9,-3.05) {Split into $r$ readers of $s$};
\node[anchor=west] at (9.3,-3.05) {$16(D+Z_s)$ items};
\end{tikzpicture}
\end{center}

{\small\noindent
\begin{tabular*}{\linewidth}{@{}l@{\hspace{.55em}}l@{\extracolsep{\fill}}l@{\extracolsep{0pt}\hspace{.55em}}l@{}}
\toprule
\multicolumn{2}{@{}l}{\textbf{Fixed by the hidden table}} & \multicolumn{2}{l@{}}{\textbf{Chosen or determined by the query}}\\
$X_i$ & label stored at leaf $i$ & $(p,s)$ & label offered to the leaves\\
$Z_s$ & integer encoded by the readers of $s$ & $w_i$ & items arriving directly at leaf $i$\\
\bottomrule
\end{tabular*}\par}
\clearpage
\subsection{Routing the items}
The first $1$ at the leaf selects the checker for $X_i$. The two copies follow identical rules up to the final bit and compare the offer with this label. On a full match the reference copy goes
to $R$ on the last bit and the return copy goes to the root. The
reference table uses the first copy at every leaf. Alternative $i$
changes just that leaf to the return copy. If $p$ matches but $s$
does not, both copies go to $R$ at the first differing value bit.
On a wrong value bit of $p$, both finish reading the remaining coded
pairs of $p$ without comparing them, then split on $1^a$ into $r$
readers, one for each $j$. Each reader reads the offered $c(s)$.

\paragraph{Generating the count with at most two successors.}
On the marker, reader $j$ selects $v=r+d_{sj}$. These switches are
the only transitions that depend on the digits. The next two bits
must both be zero. A $1$ in either position sends the item directly
to $R$, independently of $v$. On two zeros, generate exactly $v$
items in $a+1$ more steps, on either input. Delay each item another
$(r-1-j)a$ steps before it enters a doubling state. Of the $T$ zeros,
$ja+3$ then remain. Thus reader $j$ contributes $8r^j(r+d_{sj})$
items just before the last $1$, and all these items double thereafter.

For precision, a state charged with producing $v$ items in $h$ steps
has $1\le v\le2^h$. At $h>0$ it sends the positive parts of
$\lceil v/2\rceil,\lfloor v/2\rfloor$ to level $h-1$. At level zero
the item starts its delay. Use two copies of the receiving state
for equal parts, including at the start of a delay, and use $R,C$
at zero delay. The descendants of both copies have identical counts.

\paragraph{Size and promise.}
Share checker states by remaining label bits, timers by remaining
length and all delays by a common countdown. Each reader uses $3r-2$ code states, $2r$ guard states and $2\sum_{h=1}^{a+1}2^h=8r-4$ generator states, including both copies for every admissible count. This gives $13r-6$ states per reader. Counting the doubling
pair, address tree, timer and splitter, two checkers, delays and
reader components in that order gives
\[
 2+(3m-2)+(2a-2+r-1)+2(4m-4+ar+T+2)
     +2(r-1)a+r(13r-6).
\]
This is $24m+6ar-5r+5\le27m$, using $a\le r/2$.

Only the last $1$ of a successful return can restart the tree. On zeros alone all routes therefore end in $R,C$, even from unused checkers. In the reference a return checker can restart the tree just once, since no leaf selects it. Thus every schedule forces growth. In alternative $i$, repeating address $i$ and its matching offer keeps one item single from the root, witnessing disagreement.

\paragraph{Arbitrary starts and times.}
Number input bits from zero. Call a first visit to a leaf \emph{direct}
if the starting item is in the address tree, including its leaves and
intermediate code states. For an answer to change, some item must
visit the modified leaf and complete a full match there. Truncating
the check or failing it gives identical counts in the two copies.

A nondirect first visit must follow an initial return from inside the
return checker. If already waiting for $0^h1$, the return can only
occur on the first $1$. Otherwise a successful marker before this initial return has position
at most $5a$, and determines the return time. Each such return fixes,
from the word alone, the next address and the offered label, if complete.
This gives at most $5a+2$ exceptional guesses $X_i=(p,s)$ per query.
Outside these guesses, a difference must arise from a direct visit.

A direct offer starts at its leaf at $t\le4a$. A completed offer has marker at $b=t+5a+1$. Two different such times would put the later marker in the
earlier forced zeros, since $4a<T$. We consider this offer only if some positive mass reaches a
leaf directly at $t$. The prefix through $b$ has no consecutive zeros,
even from a state halfway through a coded address bit. Also the first
$1$ has position at most one.

\clearpage
\subsection{Only one unknown count survives}
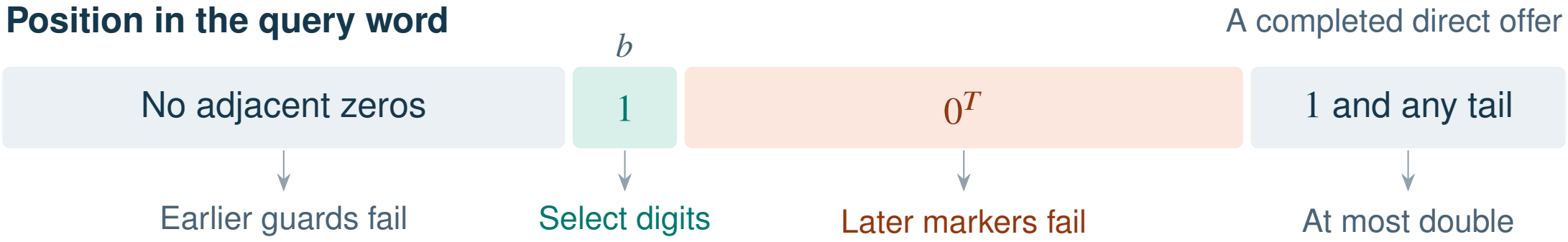
\begin{center}
\begin{tikzpicture}[ed]
\node[sub] at (0,0) {Position in the query word};
\node[sm,anchor=east] at (14.45,0) {A completed direct offer};
\fill[ice,rounded corners=2pt] (.03,-.4) rectangle (5.21,-1.15);
\fill[mint,rounded corners=2pt] (5.28,-.4) rectangle (6.24,-1.15);
\fill[peach,rounded corners=2pt] (6.31,-.4) rectangle (11.45,-1.15);
\fill[ice,rounded corners=2pt] (11.52,-.4) rectangle (14.42,-1.15);
\node at (2.62,-.78) {No adjacent zeros};
\node[text=sea] at (5.76,-.78) {$1$};
\node[text=rust] at (8.88,-.78) {$0^T$};
\node at (12.97,-.78) {$1$ and any tail};
\node[sm] at (5.76,-.2) {$b$};
\foreach \x in {2.62,5.76,8.88,12.97}
 \draw[draw=slate!60,->] (\x,-1.17) -- (\x,-1.55);
\node[sm] at (2.62,-1.82) {Earlier guards fail};
\node[sm,text=sea] at (5.76,-1.82) {Select digits};
\node[sm,text=rust] at (8.88,-1.82) {Later markers fail};
\node[sm] at (12.97,-1.82) {At most double};
\end{tikzpicture}
\end{center}

On this direct offer every digit switch before $b$ meets a $1$ among
the next two bits, so its guard removes the dependence on its digit.
Any switch from a non-tree start before its first return is by
position $5a$, strictly before $b$. A direct switch
scheduled after $b$ would fall in the forced zeros and cannot occur.

An item starting in a return checker that still needs a marker
cannot return. Its marker would precede $b$ and at least one of the
next two bits is $1$, contradicting the required $T$ zeros.
A checker already in the final countdown can return only at the
first $1$, at some $y\le1$. Its next leaf would read its first bit at
$t'=y+1+4a>t$, and its marker would be in the forced zeros since
$1\le t'-t\le4a+2<T$. In the reference there are no other returns.
Initial states past a digit switch have fixed indices independent of
the hidden digits. These observations also cover arbitrary continuations
after the final $1$.

\paragraph{The reference total.} Let $w_i$ count direct items arriving at leaf $i$ at time $t$.
These weights depend only on the query. Write $\ell$ for the number
of bits after the $T$ zeros, including the last $1$. For the offer
$(p,s)$ put $W=\sum_{p_i\ne p}w_i$. The reference total is exactly
\begin{equation}\label{eq:live-noise}
              B+8\cdot 2^\ell W Z_s ,
\end{equation}
where $B$ depends only on the query and $X$, absorbing the term in $D$.
For a nonexceptional alternative $i$ to change the answer, $w_i>0$
and $X_i=(p,s)$ are necessary. Each affected item enters $R$ in the reference and returns to the root in the alternative. During the remaining $\ell-1$ steps the former has exactly $2^{\ell-1}$ descendants and the latter has between one and $2^{\ell-1}$, even after repeated returns. The total can therefore only decrease, by at most $(2^{\ell-1}-1)w_i$. A threshold $H$ separates only if the reference reaches $H$ and the alternative falls short. For $W>0$, dividing by $8\cdot 2^\ell W$ bounds the change in units of $Z_s$ by $w_i/(16W)$ for \emph{every} suffix length.

\paragraph{Adaptive counting.}
Draw $X$ uniformly, draw all $Z_s$ independently and uniformly from
$\{0,\ldots,r^r-1\}$, and choose the alternative index independently
and uniformly. Couple the reference and the alternative by keeping
the same permutation and digits. Fix the tester's coins. A path of at most
$q=\lfloor m\log_2(m)/256\rfloor$ queries is now a fixed list once
its answer bits are specified. Say it covers index $i$ if some query
on it separates the reference and alternative $i$. The goal is to rule out
coverage of a constant fraction of the $m$ indices using few queries.
We bound three kinds of coverage on a fixed path, \emph{without} conditioning on following it. This preserves the original law of the hidden labels and digits. Take $a\ge4$ so that $h=m/16$ and $r/16$ are integers.

\emph{Exceptional guesses.} The probability of guessing labels
correctly at $h$ distinct indices among at most $(5a+2)q$ guesses
is at most
\[
        \binom{(5a+2)q}{h}(m-h)^{-h}.
\]
Indeed, for fixed guesses at distinct indices expose their labels in order without replacement. For the remaining indices we ask whether the matching leaf outweighs the combined mass $W$ of first-half mismatches. If so we count constraints on $X$. Otherwise we count constraints on $Z_s$.

\clearpage
\subsection{What a successful threshold reveals}
\emph{Dominant weights, $w_i>W$.} Order the positive direct
weights in each query decreasingly, breaking ties by index. Every
index up to and including $i$ must have first half $p$, since one wrong
first half in this segment would contribute at least $w_i$ to $W$.
Take the longest initial segment having first half $p$ in each order, empty if there is no direct offer.

If these segments cover at least $h$ distinct indices, process them in
path order, stopping at the $h$th new index. Record only the number of
\emph{new} indices taken per query, using zeros after stopping. Given
these counts and the path, recover the indices by taking that many
first unseen entries of each order. Their prescribed first halves are
the offered $p$'s. The counts sum to $h$, so there are at most
$\binom{q+h}{h}$ records. At each exposure of a new index, at most
$r$ of the remaining labels have its prescribed first half. Thus the
probability of this coverage is at most
\[
             \binom{q+h}{h}\left(\frac{r}{m-h}\right)^h .
\]
After deleting previously seen entries, the new entries still form a prefix. Hence no extra factor of $m$ per query is needed to describe unequal weights.

\emph{Other weights, $0<w_i\le W$.} Fix the permutation. A separating
threshold $H$ must satisfy
\[
             0\le B+8\cdot 2^\ell W Z_s-H
                        < 2^{\ell-1}w_i .
\]
The interval for $Z_s$ has width $w_i/(16W)\le1/16$, so at
most one integer works. Its location is fixed by the query and $X$. Each suffix $s$ occurs
at just $r$ indices, so coverage of $h$ indices requires at least
$r/16$ correct guesses of distinct independent integers. Choosing one
query for each of those suffixes gives probability at most
\[
            \binom{r}{r/16} q^{r/16} r^{-m/16}.
\]
This bound is uniform in the permutation. A query with no direct
offer can guide later choices but cannot cover a nonexceptional index.

\paragraph{Putting the bounds together.}
Write all logarithms in base two. By $\binom Nh\le(eN/h)^h$,
the first two binomial factors cost $O(m\log\log m)$ bits each.
The remaining factors contribute $-h\log m+O(m)$ for exceptional
guesses and $-(h/2)\log m+O(m)$ for dominant weights. In the third
bound choosing suffixes and queries costs $O(r\log m)$ bits, while
the guesses contribute $-(m/32)\log m$. A path covering $3h$ indices
must cover at least $h$ in one case. Summing over all three cases and
at most $2^q$ leaves, including early stops, gives probability at most
\[
  2^{q-(m/32)\log m+O(m\log\log m)}=o(1)
\]
that any path covers $3h$ indices.
On the actual reference path, independent of the chosen index, the
chance of a first disagreement is therefore at most $3/16+o(1)$.
The estimate survives averaging over coins. On the other hand,
running the tester on the two tables with the same coins gives two
correct, opposite outputs with probability at least $1/3$. Their
transcripts must then differ. This contradiction proves the lemma
along the family. For general large $n$, choose the largest $m=4^a$
with $40m\le n$ and send padding types to $R$ on either bit.
Then $m=\Theta(n)$ and padding adds only known counts. For any $n\ge2$, let zero send every type to the pair $\{1,2\}$. Let one either do the same or fix every type. Both systems are all-live and only the second has a unary cycle. Thus even the bounded initial range requires a query.
\hfill$\square$

\clearpage
\section{What the cycle test leaves out}\label{sec:contrast}

\paragraph{Why recovery still costs more.}
Lemmas~\ref{lem:unary} and~\ref{lem:live-lower} settle all-live decision. Recovery is hard even on yes-instances. For $n\ge4$ use $m=\lfloor(n-2)/2\rfloor$ sources, $m$ markers and a pair of types each producing the pair on either bit. Send padding types to the pair. Each source produces the pair on zero and an independently chosen nonempty subset of at most $k$ markers on one. Each marker produces the pair on one. On zero, marker $j>1$ moves to $j-1$ and marker one produces the pair.

Every lineage eventually reaches the pair. After $10^t$ from a source, marker $j$ contributes $2^{\max(0,t-j+1)}$ if selected. For $t=1,\ldots,m$, subtracting the increases due to earlier markers from the total increase reveals membership of $t$. Hence for large $n$ the number of distinct behaviors is
\[
           \left(\sum_{j=1}^{\min(k,m)}\binom mj\right)^m=2^{\Theta(Q)}.
\]
Under the uniform distribution on these behaviors, a fixed depth-$d$ binary tree identifies at most $2^d$ correctly. Averaging over coins proves the randomized lower bound. The two tables at the end of Section~\ref{app:live-lower} also have different finite totals, covering small $n$.

\paragraph{Even if one command is public.}
In Lemma~\ref{lem:live-lower} only a $1$ can select a hidden checker or digit, or complete a return. In the recovery family only source transitions on $1$ vary. Within each family $M_0$ is fixed and repeated zeros send every lineage to the doubling pair. The tester could build that matrix into its strategy, so both lower bounds hold even if we disclose $M_0$ in advance.

\paragraph{What changes without the growth promise?}
A type on a unary cycle may have no way to grow. For a persistent system let $R$ be the types that can reach a cycle containing a split. These are exactly the live types. Global agreement requires that every command retain at least one child in $R$ from each type in $R$, and that unary edges within $R$ be acyclic. These two conditions suffice by following a lineage in $R$. Appendix~\ref{sec:graph} proves the criterion and gives a linear-time test for explicit tables.

Under agreement a sufficiently long run of one command identifies $R$. On other inputs a monoid finiteness test checks the negative answers. This yields the equivalence in Theorem~\ref{thm:equiv} (Appendix~\ref{app:reduction}). The equivalence for polynomial-length words and the exact cost for growing $k$ remain open.

\paragraph{Why a single deletion changes the worst case.}
A deletion lets the system discard temporary items after each successful check while retaining a permanent record of every failure. We use this to encode the parity of a hidden inner product. Every finite experiment compares two separate scores, one from each party, even when it starts inside the check. Appendix~\ref{sec:ip} proves the matching lower bound of Theorem~\ref{thm:ip}. With one deletion, deciding agreement on an explicit table is PSPACE-complete (Theorem~\ref{thm:space}). Appendix~\ref{sec:access-overview} studies restricted starts. With only a fixed initial state, even testing whether that state admits a bounded schedule can cost $\Theta(2^n)$ queries for fixed $k$.

\paragraph{Related work.}
Tang and Zhang~\cite{affine} show that boundedness agreement for explicit integer affine maps is PSPACE-complete on the line and undecidable in the plane. We ask how many threshold queries suffice when the maps are hidden nonnegative matrices.

Black-box checking~\cite{peled} can save queries on protocol benchmarks~\cite{pellen}. Weighted automata learners can request exact values or counterexamples~\cite{beam,dj,fbs}. Here even the choice of output matters. With $B=k^n+1$ and $x_i=B^{i-1}$, one exact total for $|w|\le n$ reveals the entire row $r_w$ in base $B$. Hence $2n$ exact totals suffice for recovery. A threshold returns only one bit.

\label{main:end}
\clearpage\appendix
\section{Running time and consistency checks}\label{app:costs}
The row learner of Section~\ref{sec:fast} uses a trial cap $T=6(20K+2nR)$. Stop with an arbitrary output on overflow, an empty list or any inconsistency. No such inconsistency occurs before a learning error.

\paragraph{Recovery.}
Fix $k$, so $D=O(n^k)$. With trial cap $T$ a common denominator for the weights is $2^T$ times the product of list sizes at assignment, at most $2^TD^n$. Exact sums have polynomial bit length and $\ell_i\le T+\lceil\log_2 D\rceil$. Store just the left endpoints as strings of $\max_i\ell_i$ bits. Each fork splits the sorted list at the first bit where its extreme endpoints differ. There are fewer than $n$ forks.

Even after an error each row uses one candidate per position, so entries are at most $k^n$. Independence limits extensions to $2n$. Each round spends a trial or ends the extension. An empty list aborts. Bareiss elimination uses minors of polynomial bit length by Hadamard's bound. Thus recovery takes polynomial time, separately from decision on the recovered table.

\paragraph{Unary cycle detection.}
In Lemma~\ref{lem:unary}, abort if a list mixes zero and nonzero values for the row being extended, or if a quotient transition is ambiguous. Retain only rows that strictly refine the current partition, even after an incorrect answer. This keeps the number of extensions below $2n$. Each candidate is a single successor in $P$. Skipped entries already have a common zero prediction, so they need no trial or update. The charge bound is $\lceil 2n\log_2 n\rceil$ and the weight denominator bound becomes $2^T n^n$.

On every execution path the stored row entries lie in $[0,k]$. Predicted subset sums are at most $nk$ and all thresholds are at most $nk+1$. Even after an error the actual total is at most $n k^n$ for a binary start and a word of length at most $n$. The oracle returns only one bit. Computing partitions, filtering lists, searching the prefix code and testing the quotient for cycles all take polynomial time for every $2\le k\le n$.

\section{Decision lower bounds with and without deletion}\label{sec:ip}
For each infinite word $\alpha$ write $B_\alpha$ for the starts bounded under $\alpha$.
\begin{lemma}\label{lem:unit}
For each infinite word $\alpha$, $B_\alpha$ consists of exactly those populations supported on $\{i:e_i\in B_\alpha\}$. Consequently global agreement fails if and only if it fails at some $e_i$.
\end{lemma}
\begin{proof}
For each prefix $w$, $\size{M_wx}=\sum_i x_i\size{M_we_i}$. This nonnegative sum stays bounded iff each occupied type stays bounded. Given two different verdicts, replay both words from a type unbounded on the second word.
\end{proof}

\subsection{Comparing separate scores}
For independent uniform strings $X,Y\in\{0,1\}^L$ write
$\mathrm{IP}(X,Y)=\sum_j X_jY_j\bmod 2$.
In a comparison protocol~\cite{realcc}, a node asks whether $f(X)\ge g(Y)$ for arbitrary real-valued functions chosen using the previous answers. Vardi et al.~\cite{vardi} (Theorem 32) prove a linear lower bound for exact real communication of inner product. For bounded error we simulate comparisons on product inputs at constant expected bit cost, regardless of score precision.

\begin{lemma}\label{lem:real}
For $L\ge2$, a randomized tree of such comparisons computing $\mathrm{IP}$ or its complement with error at most $1/3$ under this distribution has worst-case depth $\Omega(L)$.
\end{lemma}
\begin{proof}
Let $q$ be the worst-case depth. Fix the coins to get a deterministic tree of depth at most $q$ and average error at most $1/3$. Simulate it by ordinary communication. Conditional on the \emph{full bit transcript} so far, the inputs are uniform on a rectangle $A\times B$. Conditioning only on the comparison answers would not have this property.

At the current comparison both parties take $u$ at rank $\lfloor |A|/2\rfloor+1$ in the sorted multiset $\{f(x):x\in A\}$. Alice sends two bits for the sign of $f(X)-u$. Bob sends one bit for $g(Y)\le u$. If $f(X)=u$, Bob's bit answers the question. If $f(X)>u\ge g(Y)$ or $f(X)<u<g(Y)$ the answer is also determined. Otherwise repeat on the smaller rectangle. For either value of Bob's bit, at most half of Alice's inputs require repetition, since each strict side of the median contains at most $|A|/2$ entries. Bob's bit alone leaves Alice uniform on $A$. Every full transcript still describes a rectangle. Thus each repetition shrinks $A$ and the probability of reaching round $j$ is at most $2^{1-j}$. The expected cost conditional on entering this comparison is at most $3\sum_{j\ge1}2^{1-j}=6$ bits. Both parties know the answer and the next node. Summing over the at most $q$ comparisons gives expected cost at most $6q$.

For $L\ge2$, a constant answer has error at least $(1-2^{-L})/2>1/3$, so $q>0$. Stop after $72q$ bits, answering zero on truncation. Markov's inequality bounds the added error by $1/12$. The error is then at most $5/12$, so the sign of the output has absolute correlation at least $1/6$ with $H_{xy}=(-1)^{\mathrm{IP}(x,y)}$. For the standard discrepancy bound~\cite{ipcc}, observe that $HH^{\mathsf T}=2^L I$, since distinct rows cancel in pairs by flipping a bit on which their indices differ. By Cauchy--Schwarz each leaf rectangle contributes at most
\[
      2^{-2L}\bigl|\mathbf1_A^{\mathsf T}H\mathbf1_B\bigr|
      \le 2^{-2L}\sqrt{|A||B|\,2^L}\le 2^{-L/2}.
\]
There are at most $2^{72q}$ leaves, giving $72q\ge L/2-\log_2 6$.
\end{proof}

\subsection{Encoding the bit in agreement}
\begin{proof}[Decision lower bound in Theorem~\ref{thm:ip}]
Let $m,s,d\ge1$, $2s\le k$, and $L=msd$. Each party holds $m$ rows of $s$ strings of length $d$, denoted by $X_{ih}$ and $Y_{ih}$. A word will propose the two inputs together. Its syntax and the parity of the proposed inner product are public checks. Whether the proposed bits are correct is checked separately for each party.

Use eight letters $\#,!,a,z$ and the four data letters $\mathcal D=\{00,01,10,11\}$, each pair treated as one symbol. A successful interval between consecutive tests $\#$ has the form
\[
                   !\,\bigl(a\,!\,(zD^d)^s\bigr)^m .
\]
Slot $h$ of row $i$ gives $X_{ih}$ and $Y_{ih}$ on the first and second tracks. An odd number of data letters must be $11$ (Figure~\ref{fig:ip}).

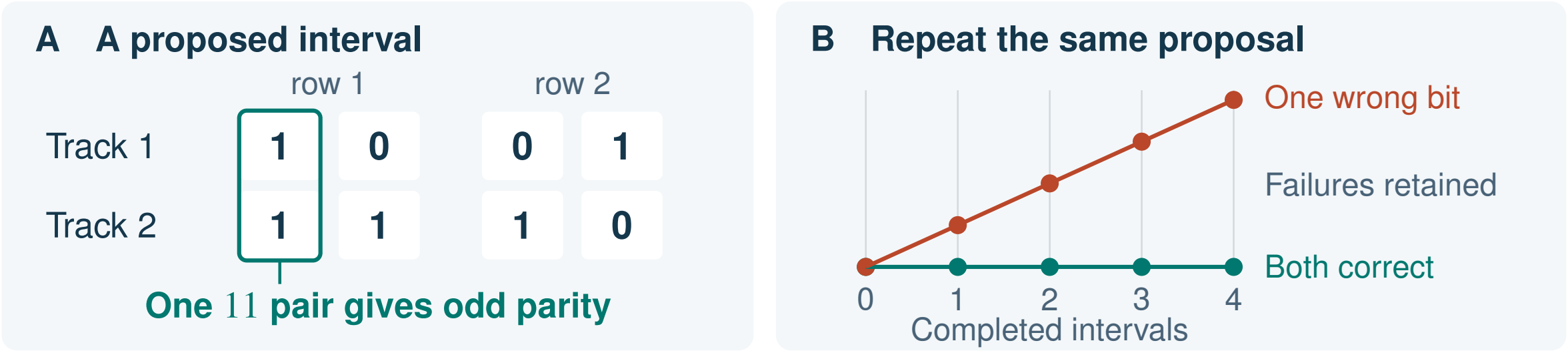
\begin{figure}[!ht]
\centering
\resizebox{.97\linewidth}{!}{\begin{tikzpicture}[ed]
\fill[ice!55,rounded corners=4pt] (0,0) rectangle (7.03,3.26);
\fill[ice!55,rounded corners=4pt] (7.24,0) rectangle (14.63,3.26);
\node[sub] at (.25,2.88) {A\quad A proposed interval};
\node[sub] at (7.5,2.88) {B\quad Repeat the same proposal};
\node[anchor=west] at (.35,1.91) {Track 1};
\node[anchor=west] at (.35,1.17) {Track 2};
\foreach \x/\xv/\yv in {2.6/1/1,3.53/0/1,4.87/0/1,5.8/1/0}{
\foreach \y/\v in {1.91/\xv,1.17/\yv}{
\fill[white,rounded corners=1.8pt] (\x-.38,\y-.32) rectangle (\x+.38,\y+.32);
\node[font=\sffamily\bfseries] at (\x,\y) {\v};}}
\draw[sea,rounded corners=2pt,line width=1.1pt] (2.22,.84) rectangle (2.98,2.24);
\node[sm] at (3.06,2.5) {row 1};
\node[sm] at (5.34,2.5) {row 2};
\draw[sea,line width=.8pt] (2.6,.84)--(2.6,.62);
\node[font=\sffamily\small\bfseries,text=sea] at (3.52,.39) {One $11$ pair gives odd parity};
\foreach \i in {0,...,4}{
\pgfmathsetmacro{\ax}{8.08+.86*\i}
\draw[rail] (\ax,.75)--(\ax,2.43);
\node[sm] at (\ax,.48) {\i};
\fill[sea] (\ax,.78) circle (2.4pt);
\fill[coral] (\ax,.78+.39*\i) circle (2.4pt);}
\draw[sea,line width=1.1pt] (8.08,.78)--(11.52,.78);
\draw[coral,line width=1.1pt] (8.08,.78)--(11.52,2.34);
\node[sm,anchor=west,text=coral] at (11.75,2.34) {One wrong bit};
\node[sm,anchor=west,text=sea] at (11.75,.78) {Both correct};
\node[sm,anchor=west] at (11.75,1.55) {Failures retained};
\node[sm] at (9.8,.17) {Completed intervals};
\end{tikzpicture}}
\caption{With $m=2$, $s=1$ and $d=2$ the proposed strings are $1001$ and $1110$. The public parser sees odd parity. When one hidden bit differs, a checker leaves one permanent failure per interval. Panel B counts failures only, excluding temporary items and the clock.}\label{fig:ip}
\end{figure}

\emph{Clock and format.}
A clock $\mathsf{Clk}$ yields $\mathsf{Clk}+T$ on $\#$ and $\mathsf{Clk}+G$ otherwise. Garbage $G$ is deleted on $\#$ and fixed otherwise. Failure $F$ is fixed forever. Unspecified transitions give $F$ (full table in Appendix~\ref{app:clock-table}). On $!$, $T$ produces $C_0$ and a parser in its initial state. The parser checks repetitions of the single row pattern $a\,!\,(zD^d)^s$ by recording the next offset modulo $2+s(d+1)$ and a parity bit, initially zero, toggled on $11$. At a test it yields $G$ only at offset zero with odd parity, and $F$ otherwise.

The types $C_0,\ldots,C_m$ ignore all letters except $a$ and $\#$. On $a$, $C_{i-1}$ produces $C_i+L_i$ for $1\le i\le m$, while $C_m$ fails. On $\#$ only $C_m$ succeeds, yielding $G$. Together the parser and counter enforce the exact number and lengths of rows.

\emph{Separate comparisons of the two tracks.}
On $!$, $L_i$ produces the following $2s$ distinct children,
\[
              W^1_{h,X_{ih}},\quad W^2_{h,Y_{ih}}
                        \qquad (1\le h\le s).
\]
For each track include every $W^b_{h,v}$ with $1\le h\le s$ and $|v|=d$. A waiter fails on $\#,!,a$. It skips data letters and counts down its index on each $z$. On the $h$th such marker it enters the checker for $v$ on track $b$. A checker consumes one data letter at a time, requiring the next prescribed bit on its track. A match leads to the remaining suffix checker or to $G$ on the final bit. Use one type per track and nonempty suffix of length at most $d$. A mismatch, a premature test or a misplaced marker produces $F$.

\emph{Correctness.}
Every batch launched by a test leaves a permanent failure by the next test unless the interval meets all the requirements. Indeed, any format error is caught by $T$, the parser or the counter. On a well-formed interval each checker sees exactly its designated bits. Thus an interval succeeds precisely when it spells the two inputs and their inner product is odd. If it succeeds, repeating a test followed by that interval keeps the population from $\mathsf{Clk}$ bounded. Garbage from one batch is gone by the second subsequent test. Using no tests gives unbounded growth from the same start. If no interval succeeds, finitely many tests leave an infinite tail of garbage production, and infinitely many tests accumulate failures. Without a clock all runs are bounded, even from internal states. Each $C$ lineage launches at most $m$ groups, and no parser, waiter or checker can launch another group. A single nonclock item thus gives at most $2+2ms$ items at any time. Consequently global agreement holds exactly when $\mathrm{IP}(X,Y)=0$.

\emph{Binary coding.}
Encode the eight letters bijectively by triples of bits. For every type include a copy for each prefix of length zero, one or two. The first two bits extend the prefix without splitting. The third executes the decoded transition and resets every child to the empty prefix. This multiplies the number of types by seven, leaves just one zero column and uses at most $2s$ children per column. A lone item starting in any prefix copy decodes a stream with a possibly constrained first letter. If agreement held before coding, all these streams give the same verdict at its underlying type, since intermediate steps preserve totals. Lemma~\ref{lem:unit} extends this to arbitrary mixtures of phases. Conversely any disagreement lifts from the empty prefix. Padding by isolated fixed types preserves both the promise and the answer. These types add an input-independent constant to every total.

\emph{All finite tests separate.}
Write $T_{X,Y}(x,w)$ for the total on the coded table and use $0$ for the string $0^L$. For every $x,w$, including internal starts, mixed phases and incomplete last triples,
\begin{equation}\label{eq:separate}
     T_{X,Y}(x,w)=T_{X,0}(x,w)+T_{0,Y}(x,w)-T_{0,0}(x,w).
\end{equation}
Only the launches from the $L_i$ depend on the hidden strings. Each launch yields two lists of children depending on separate inputs, and none can ever reach another launch. The times and multiplicities of all launches are independent of both inputs. Summing their contributions and those of all other paths proves~\eqref{eq:separate}. In fact the same identity holds entrywise for the whole matrix product. In the path expansion a term either uses no launch or uses just one edge depending on one party. The descendants of that edge belong to the closed set of waiters, checkers, garbage and failure types, including their prefix copies. Thus even an adaptive test at threshold $h$ compares Alice's score $T_{X,0}(x,w)$ with Bob's score $h+T_{0,0}(x,w)-T_{0,Y}(x,w)$. Lemma~\ref{lem:real} applies directly to the decision bit.

\emph{Parameters.}
The uncoded table uses
$4+(m+1)+m+2(2+s(d+1))+2s2^d+2(2^{d+1}-2)$ types.
For $n\ge256$ set $m=\lfloor n/128\rfloor$, $s=\min(\lfloor k/2\rfloor,\lfloor m/2\rfloor)$ and $d=\lfloor\log_2(m/s)\rfloor$. Then $m\ge2$, $s,d\ge1$, $d+1\le2^d$ and $2^d\le s2^d\le m$. The coded table uses at most $7(10m+5)\le 70n/128+35<n$ types. Since $n/256\le m\le n/128$ and $k/768\le s\le k/2$, we have $\max(2,n/(128k))\le m/s\le 6n/k$. Thus $d=\Theta(\log(1+n/k))$ uniformly, using $d\ge1$ when $n/k$ is bounded. For smaller dimensions see Appendix~\ref{sec:budget}.
\end{proof}

By~\eqref{eq:separate}, even a threshold test on a finite linear combination of entries of different word products compares separate scores. The same lower bound follows. A query returning an entire trace need not be one comparison.

\subsection{A consequence for path counting}\label{sec:path}
In a two-letter nondeterministic automaton with all states final, $\size{M_we_i}$ counts paths labeled $w$ from $i$. Recovery returns a table realizing this function for all words. Its other states need not reproduce their original counts.

\begin{corollary}\label{cor:paths}
Let $n\ge3$. Suppose each state has at most $k$ successors per letter, $2\le k\le n$, with either zero or one missing state--letter transition. A query tests the total path count from any chosen multiset of named states against a threshold. Fix a state $i$. Deciding whether some infinite word has bounded prefix counts from $i$ and recovering the path-count function of $i$ each take $\Theta(nk\log(1+n/k))$ randomized queries at error $1/3$. The learner may initialize any subset of states, including those omitting $i$.
\end{corollary}
\begin{proof}
With one deletion take the empty-prefix clock as $i$. Without deletion use a single launch $\mathsf{Clk}\to T+U$ on every letter. Keep $G$ fixed, set $F\to F+G$ on every letter, and send the new guard $U$ to $G$ on $\#$ and to $U+G$ otherwise. All other rules stay unchanged. Ignore the launch letter. If no $\#$ follows, the guard grows forever. At the first subsequent $\#$, an invalid interval has produced a failure that grows forever. A valid interval leaves only fixed items. Thus from $\mathsf{Clk}$ a bounded run exists exactly for odd inner product.

The extra guard gives at most $7(10m+6)<n$ coded types for $n\ge256$. The launches from $L_i$ remain separate as in~\eqref{eq:separate}, giving the same lower bound. This argument concerns a specified start only. The guard itself is always sensitive. Theorem~\ref{thm:fast} recovers all counts, and counts at $i$ suffice for decision by the bounded-trajectory test~\cite{jungers}.
\end{proof}
Finite ambiguity requires a uniform bound over \emph{all} finite words~\cite{weber}. For a finite semigroup generated by binary matrices, Kiefer et al.~\cite{kmrw} bound the sum of the entries of every product by $2^{O(n)}$. Here a bound along the prefixes of \emph{one} infinite word suffices, even if other products grow arbitrarily large.

\subsection{Global agreement without deletion}\label{sec:offset}
The clock in the one-deletion construction splits forever. Without deletion this precludes a bounded run. We instead hide a path that can return to its start. A threshold can miss the extra items this path produces, even if the experiment starts at every possible entrance.

\begin{theorem}[Global agreement under persistence]\label{thm:persist}
For $n\ge2$, with two persistent binary matrices and at most two ones per column, deciding global agreement requires $\Omega(n\log n)$ randomized threshold queries, even with arbitrary initial multiplicities and word lengths. Hence for every fixed $k\ge2$ the randomized costs of decision and recovery under persistence are both $\Theta(n\log n)$.
\end{theorem}
\begin{proof}
For large $n$ take the largest $m=2^d$ with $11m-1\le n$, so $m=\Theta(n)$ and $d\ge5$. Index addresses and offsets by $J=\{0,1\}^d$. For each $r\in\{1,\ldots,m\}^J$ the reference has only bounded runs. Read $d$ address bits, then $1$ to split (Figure~\ref{fig:offset}). On $j\,1\,0^{2m}1$ one branch produces $1+r_j$ fixed items. Only in alternative $(i,j)$ at address $i$ can the other return to the root by matching those bits. Repetition causes growth, while $0^\omega$ stays bounded.

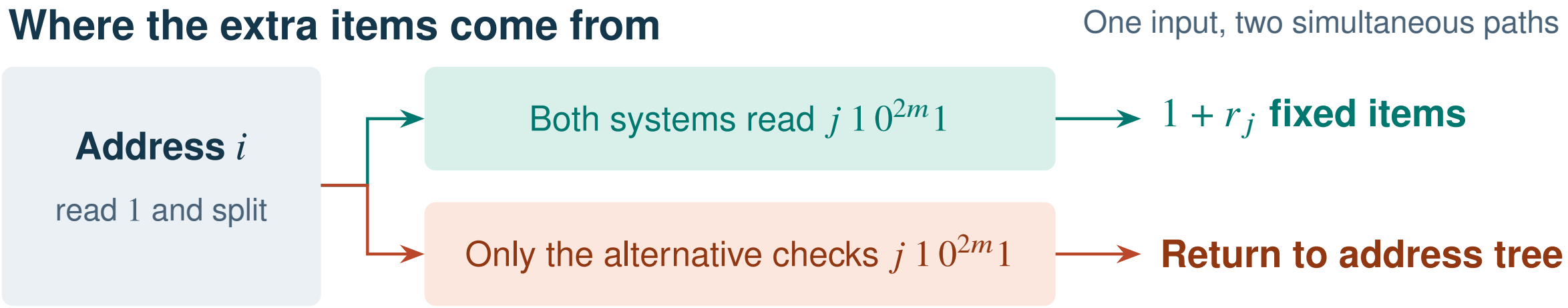
\begin{figure}[!ht]
\centering
\resizebox{.97\linewidth}{!}{\begin{tikzpicture}[ed]
\node[head] at (0,0) {Where the extra items come from};
\node[sm,anchor=east] at (14.8,0) {One input, two simultaneous paths};
\fill[ice,rounded corners=3pt] (0,-.4) rectangle (3.02,-2.66);
\node[font=\sffamily\bfseries] at (1.51,-1.15) {Address $i$};
\node[sm] at (1.51,-1.78) {read $1$ and split};
\fill[mint,rounded corners=3pt] (4,-.4) rectangle (9.97,-1.38);
\fill[peach,rounded corners=3pt] (4,-1.68) rectangle (9.97,-2.66);
\draw[->,sea,thick] (3.02,-1.52) -- (3.46,-1.52) |- (4,-.89);
\draw[->,coral,thick] (3.02,-1.52) -- (3.46,-1.52) |- (4,-2.17);
\node[text=sea] at (6.98,-.89) {Both systems read $j\,1\,0^{2m}1$};
\node[text=rust] at (6.98,-2.17) {Only the alternative checks $j\,1\,0^{2m}1$};
\draw[->,sea,thick] (9.97,-.89) -- (10.78,-.89);
\draw[->,coral,thick] (9.97,-2.17) -- (10.78,-2.17);
\node[anchor=west,text=sea,font=\sffamily\bfseries] at (10.9,-.89) {$1+r_j$ fixed items};
\node[anchor=west,text=rust,font=\sffamily\bfseries] at (10.9,-2.17) {Return to address tree};
\end{tikzpicture}}
\caption{The reference sends the lower branch to a fixed item. A successful return first changes only the type of that item. A second split is needed to change the total.}\label{fig:offset}
\end{figure}

\begin{locallemma}[One offset per query]\label{lem:offset}
For each query $Q$, its start and word fix a column $j_Q$ and a set $E_Q$ of at most $\sqrt m+d+3$ pairs. Its threshold then fixes an interval $I_Q$ of at most $4\sqrt m$ integers. For every $r$ and $(i,j)\notin E_Q$, if the alternative and reference at the same $r$ answer $Q$ differently, then $j=j_Q$ and $r_j\in I_Q$.
\end{locallemma}

\emph{Why only one offset?} Number bits from zero. A successful check from an occupied address-tree state requires $1\,j\,1\,0^{2m}1$ beginning at some $t\le d$. Put $s=t+d+1$. This $t$ is unique since any later candidate needs a $1$ among the forced zeros after $s$. At $s$ the offset branch enters a counter at $2m-r_j$. Each zero decrements it, emitting an extra item only if already nonpositive. The first $m$ zeros are silent. Thus the $1$ at $s\le2d+1<m$ stops all earlier entries before they emit, including starts in the offset tree. Later direct entries require a $1$ during the forced zeros. An item starting inside a counter has a fixed index independent of $r$.

Even an initial checker cannot add a second offset. A checker still awaiting $v\,1\,0^{2m}1$ with $|v|\le d$ fails by $s$. One awaiting $0^b1$ can return only on the first $1$, at $y\le t$. It reaches a leaf at $t'=y+1+d$. Its counter would need a $1$ at $t'+d+1$, but $s+1\le t'+d+1\le s+d+1\le s+2m$, all forced zeros.

Even without a direct check, the two forms of checker suffix give at most $d+2$ first return times. Each fixes at most one exceptional pair via the next address and target. If no occupied address-tree start can complete a check, take the empty interval. Otherwise let $w_i$ count direct arrivals at $i$ at time $t$. The reference total is $B+Wr_j$ with $B$ independent of $r$ and $W=\sum_i w_i>0$. Exclude $(i',j)$ if the next $d$ bits after the direct return name $i'$. Every other return adds between zero and $m+1$ items by persistence and at most one more split at an address. The increase may depend on $r$. Exclude also the at most $\sqrt m$ pairs $(i,j)$ with $w_i>W/\sqrt m$. A separating threshold $H$ now requires $0<H-B-Wr_j\le(m+1)W/\sqrt m$ (Appendix~\ref{app:offset}).

\emph{Adaptive queries.} Draw all offsets and the hidden pair independently and uniformly. Fix the tester's coins. Suppose it asks at most $q\le m\log_2(m)/64$ queries.

For each leaf $\ell$ let $S_\ell(r)$ contain columns $j$ with $r_j\in I_Q$ for some query on its path with $j_Q=j$. Fix $\ell$ without conditioning on reaching it. If $q_j$ queries on the path have $j_Q=j$, then $p_j=\Pr(j\in S_\ell(r))\le4q_j/\sqrt m$. Memberships are independent across columns. For $a=m/8$, $\Pr(|S_\ell(r)|\ge a)$ is at most
\[
 \sum_{|S|=a}\prod_{j\in S}p_j
 \ \le\ \frac{(\sum_j p_j)^a}{a!}
 \ \le\ \left(\frac{4 e q}{a\sqrt m}\right)^a .
\]
Taking the union over at most $2^q$ leaves, including early stops, gives
$\Pr(\exists\ell:\ |S_\ell(r)|\ge a)\le 2^q(4eq/(a\sqrt m))^a=o(1)$.
For $q\ge1$ the base-two logarithm is at most $q-(m/16)\log_2 m+O(m\log\log m)$.

Thus with probability $1-o(1)$ the actual reference path hits fewer than $m/8$ columns. Together its queries have at most $q(\sqrt m+d+3)=o(m^2)$ exceptional pairs. A first disagreement must occur on this path, with probability at most $1/8+o(1)$ even averaging over coins. Yet correctness on both inputs with shared coins has probability at least $1-2/3=1/3$ and forces disagreement. This contradiction proves the bound. Apply Theorem~\ref{thm:fast} for recovery and Appendix~\ref{sec:budget} for small $n$.
\end{proof}

\emph{Two classical applications.}
From each item the reference yields at most $m+2$ items. In every alternative the root has unbounded counts. This proves the lower bound for finite ambiguity and monoid finiteness (Corollary~\ref{cor:classical}).

\section{Population limits and access to states}\label{sec:access-overview}
\subsection{Limiting the starting population}
Suppose that each experiment starts with at most $p$ items. The decision still ranges over all starts.

\begin{theorem}[The cost of limiting the initial population]\label{thm:population}
For each fixed $k\ge2$, consider two binary $n\times n$ matrices with at most $k$ ones per column and exactly one zero column in total. For $n\ge2$ and every integer $p\ge1$, the deterministic adaptive cost of deciding global agreement with $\size{x}\le p$ per threshold test is
\begin{equation}\label{eq:population}
       \Theta\!\left(n\log n+\frac{n^2}{\log(p+1)}\right).
\end{equation}
The upper bound allows any number of zero columns. Recovery uses words of length at most $n$ and binary starts for $p\le n^2$. Its $2^{O_k(n)}$ running time excludes any subsequent decision on the recovered table. With no zero columns and fixed $k\ge3$, the same order holds for every $p\ge1$ by Theorem~\ref{thm:persist} and Proposition~\ref{prop:three}.
\end{theorem}

Appendix~\ref{sec:budget} uses coin weighing for the lower bound and detecting matrices~\cite{cantor,lind} for recovery.

\subsection{How much can a reset change?}\label{sec:reset}
On one state, testing $ce_j$ against $h$ is equivalent to testing $e_j$ against $\lceil h/c\rceil$ for $c\ge1$.
\begin{theorem}[The cost of initialization]\label{thm:access}
In Corollary~\ref{cor:paths}, for each fixed $k\ge2$ the two tasks have the following randomized query complexities at error $1/3$.
\begin{center}\normalfont\small
\begin{tabular}{@{}lcc@{}}
\toprule
Allowed initial states per test & Bounded run from $i$? & All path counts from $i$\\
\midrule
Any subset & $\Theta(n\log n)$ & $\Theta(n\log n)$\\
Any one state & $\Theta(n^2)$ & $\Theta(n^2)$\\
Only $i$ & $\Theta(2^n)$ & $\Theta(2^n)$\\
\bottomrule
\end{tabular}
\end{center}
The rows hold with zero or one deletion. For multisets of at most $p\ge1$ items per test, let $b=\lceil n/p\rceil$. Randomized recovery of \emph{all} totals costs $\Theta_k(nb\log n/\log(1+b))$.
Both global agreement and existence from $i$ require $\Omega(n\log n+n^2/p)$ queries. Thus each costs $\Theta_{k,\varepsilon}(n^2/p)$ for $p\le n^{1-\varepsilon}$ and any fixed $0<\varepsilon<1$.
\end{theorem}
\paragraph{Proof idea.}
One state probes one address--word pair. From $i$ alone a password is necessary. Weighted W-method tests~\cite{kr} give matching upper bounds (Appendix~\ref{app:access}).

For capped recovery, randomly regroup positions until errors stop cancelling. In the lower bound a word selects one target, where two hidden addresses have opposite effects. To recover every target, most must separate many address pairs despite the cap (Appendices~\ref{app:recovery-ub} and~\ref{app:recovery-lb}). The latter systems are all bounded. For decision a gap remains, for example at $p=\lfloor n/\log_2 n\rfloor$.

\begin{corollary}[Finite ambiguity and monoid finiteness]\label{cor:classical}
Let $n\ge3$ and fix $k\ge2$. For two persistent binary matrices with at most $k$ ones per column all three rows of Theorem~\ref{thm:access} hold for finite ambiguity from $i$ and for finiteness of the generated matrix monoid. The latter requires all states reachable from $i$ in the last row. Without that promise the last task is impossible.
\end{corollary}
For finite ambiguity test for a productive cycle reachable from $i$ (Appendix~\ref{app:access}).

\section{Proofs for deterministic experiments}\label{sec:budget}
We give the details of Theorem~\ref{thm:population}. The term $\Omega(n\log n)$ follows from Theorem~\ref{thm:ip}. We prove the population term even if each experiment returns every intermediate total. The hard family uses $k=2$.
\subsection{Hiding growth by cancellation}

Fix $d\ge1$, $m=2^d$ and $P=3d+4$. A system hides a word $j\in\{0,1\}^d$ and a vector $z\in\{-1,0,1\}^{m}$ indexed by the $d$-bit addresses. All choices with $z=0$ give the same reference system.

Each active item follows a cycle of $P$ phases. Within a cycle it carries a sign $\sigma\in\{-1,+1\}$ or is neutral. There is one neutral type $B_h$ per phase $0\le h<P$. Neutral items advance to the next neutral phase, modulo $P$. The last two phases also produce auxiliary items as specified below. The two signed copies obey the following rules.
\begin{enumerate}[label=\arabic*.]
\item From the root $R^\sigma$, read $d$ bits along a complete binary tree to an address $U_i^\sigma$. Ignore the next bit. If $z_i=0$, enter $B_{d+1}$. Otherwise begin checking $j$ with sign $\sigma z_i$.
\item Match $j$, then the delimiter $0^d1$. A mismatch goes to the neutral type of the next phase. To check $j$ use one type for each possible nonempty remaining suffix, shared among addresses. For the delimiter use one type per remaining length. A successful check retains its sign through the last two phases.
\item In the penultimate step each active item advances and emits one auxiliary. A positive item emits $C$. Negative and neutral items emit $D$. In the last step, on bit $a$, each active item returns to its own root ($B_0$ if neutral), emitting a permanent $H$ unless it is negative. On $0$, $C$ becomes $H$ and $D$ disappears. On $1$, $C$ becomes $H+H'$ and $D$ becomes $H$. Both $H$ and $H'$ are fixed by both commands.
\end{enumerate}
The sole zero column deletes $D$ on $0$. Each signed copy uses $(m-1)+m+(2m-2)+(d+1)+2=4m+d$ types. Including the neutral cycle and four auxiliary or permanent types gives $8m+5d+8$ types.

In the reference system, every active item becomes neutral by the first address it leaves, or earlier. It then produces permanent items forever. Starts with only auxiliary or permanent items remain bounded. Thus the reference has global agreement. If some $z_i=1$, a negative root can repeatedly choose $i$, pass the check and finish on bit zero. Each cycle starts and ends with a single negative root, rising to two items for one tick. The stream $0^\omega$ must enter the neutral cycle from that same root, since even a correct address and target cannot pass the last $1$ of the delimiter.

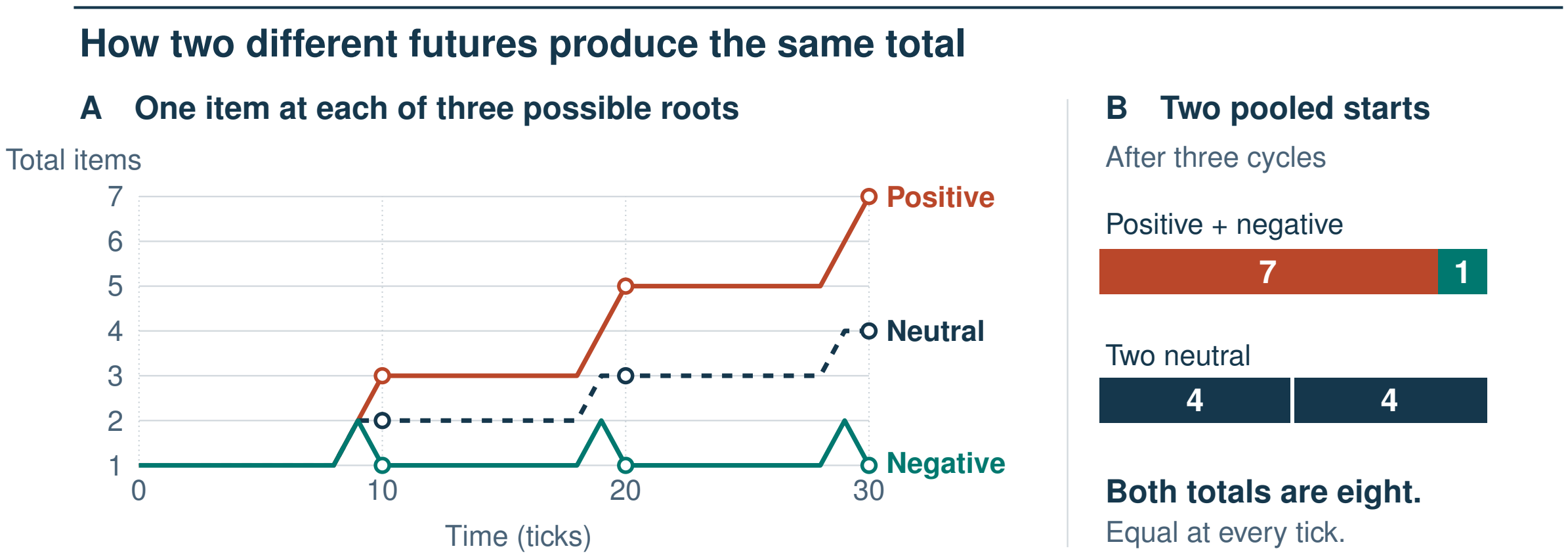
\begin{figure}[!ht]
\centering
\resizebox{.985\linewidth}{!}{%
\begin{tikzpicture}[ed]
\draw[ink,line width=.8pt] (0,.4)--(15.3,.4);
\node[head] at (0,0) {How two different futures produce the same total};
\node[sub] at (0,-.66) {A\quad One item at each of three possible roots};
\node[sub] at (10.54,-.66) {B\quad Two pooled starts};
\draw[rail] (10.21,-.54)--(10.21,-5.14);
\node[sm] at (0,-1.16) {Total items};
\draw[rail] (0.670,-4.300)--(8.170,-4.300);
\node[sm,anchor=east] at (0.570,-4.300) {1};
\draw[rail] (0.670,-3.840)--(8.170,-3.840);
\node[sm,anchor=east] at (0.570,-3.840) {2};
\draw[rail] (0.670,-3.380)--(8.170,-3.380);
\node[sm,anchor=east] at (0.570,-3.380) {3};
\draw[rail] (0.670,-2.920)--(8.170,-2.920);
\node[sm,anchor=east] at (0.570,-2.920) {4};
\draw[rail] (0.670,-2.460)--(8.170,-2.460);
\node[sm,anchor=east] at (0.570,-2.460) {5};
\draw[rail] (0.670,-2.000)--(8.170,-2.000);
\node[sm,anchor=east] at (0.570,-2.000) {6};
\draw[rail] (0.670,-1.540)--(8.170,-1.540);
\node[sm,anchor=east] at (0.570,-1.540) {7};
\draw[slate!30,densely dotted] (0.670,-4.300)--(0.670,-1.540);
\node[sm,anchor=north] at (0.670,-4.383) {0};
\draw[slate!30,densely dotted] (3.170,-4.300)--(3.170,-1.540);
\node[sm,anchor=north] at (3.170,-4.383) {10};
\draw[slate!30,densely dotted] (5.670,-4.300)--(5.670,-1.540);
\node[sm,anchor=north] at (5.670,-4.383) {20};
\draw[slate!30,densely dotted] (8.170,-4.300)--(8.170,-1.540);
\node[sm,anchor=north] at (8.170,-4.383) {30};
\node[sm,anchor=north] at (4.57,-4.85) {Time (ticks)};
\draw[coral,line width=1.35pt,line join=round] (0.670,-4.300)--(0.920,-4.300)--(1.170,-4.300)--(1.420,-4.300)--(1.670,-4.300)--(1.920,-4.300)--(2.170,-4.300)--(2.420,-4.300)--(2.670,-4.300)--(2.920,-3.840)--(3.170,-3.380)--(3.420,-3.380)--(3.670,-3.380)--(3.920,-3.380)--(4.170,-3.380)--(4.420,-3.380)--(4.670,-3.380)--(4.920,-3.380)--(5.170,-3.380)--(5.420,-2.920)--(5.670,-2.460)--(5.920,-2.460)--(6.170,-2.460)--(6.420,-2.460)--(6.670,-2.460)--(6.920,-2.460)--(7.170,-2.460)--(7.420,-2.460)--(7.670,-2.460)--(7.920,-2.000)--(8.170,-1.540);
\filldraw[fill=white,draw=coral,line width=1.05pt] (3.170,-3.380) circle (2.0pt);
\filldraw[fill=white,draw=coral,line width=1.05pt] (5.670,-2.460) circle (2.0pt);
\filldraw[fill=white,draw=coral,line width=1.05pt] (8.170,-1.540) circle (2.0pt);
\node[sm,anchor=west,text=coral,font=\sffamily\footnotesize\bfseries] at (8.29,-1.54) {Positive};
\draw[ink,dashed,line width=1.35pt,line join=round] (0.670,-4.300)--(0.920,-4.300)--(1.170,-4.300)--(1.420,-4.300)--(1.670,-4.300)--(1.920,-4.300)--(2.170,-4.300)--(2.420,-4.300)--(2.670,-4.300)--(2.920,-3.840)--(3.170,-3.840)--(3.420,-3.840)--(3.670,-3.840)--(3.920,-3.840)--(4.170,-3.840)--(4.420,-3.840)--(4.670,-3.840)--(4.920,-3.840)--(5.170,-3.840)--(5.420,-3.380)--(5.670,-3.380)--(5.920,-3.380)--(6.170,-3.380)--(6.420,-3.380)--(6.670,-3.380)--(6.920,-3.380)--(7.170,-3.380)--(7.420,-3.380)--(7.670,-3.380)--(7.920,-2.920)--(8.170,-2.920);
\filldraw[fill=white,draw=ink,line width=1.05pt] (3.170,-3.840) circle (2.0pt);
\filldraw[fill=white,draw=ink,line width=1.05pt] (5.670,-3.380) circle (2.0pt);
\filldraw[fill=white,draw=ink,line width=1.05pt] (8.170,-2.920) circle (2.0pt);
\node[sm,anchor=west,text=ink,font=\sffamily\footnotesize\bfseries] at (8.29,-2.92) {Neutral};
\draw[sea,line width=1.35pt,line join=round] (0.670,-4.300)--(0.920,-4.300)--(1.170,-4.300)--(1.420,-4.300)--(1.670,-4.300)--(1.920,-4.300)--(2.170,-4.300)--(2.420,-4.300)--(2.670,-4.300)--(2.920,-3.840)--(3.170,-4.300)--(3.420,-4.300)--(3.670,-4.300)--(3.920,-4.300)--(4.170,-4.300)--(4.420,-4.300)--(4.670,-4.300)--(4.920,-4.300)--(5.170,-4.300)--(5.420,-3.840)--(5.670,-4.300)--(5.920,-4.300)--(6.170,-4.300)--(6.420,-4.300)--(6.670,-4.300)--(6.920,-4.300)--(7.170,-4.300)--(7.420,-4.300)--(7.670,-4.300)--(7.920,-3.840)--(8.170,-4.300);
\filldraw[fill=white,draw=sea,line width=1.05pt] (3.170,-4.300) circle (2.0pt);
\filldraw[fill=white,draw=sea,line width=1.05pt] (5.670,-4.300) circle (2.0pt);
\filldraw[fill=white,draw=sea,line width=1.05pt] (8.170,-4.300) circle (2.0pt);
\node[sm,anchor=west,text=sea,font=\sffamily\footnotesize\bfseries] at (8.29,-4.30) {Negative};
\node[sm,anchor=west] at (10.54,-1.16) {After three cycles};
\node[sm,text=ink,anchor=west] at (10.54,-1.85) {Positive + negative};
\fill[coral] (10.54,-2.54) rectangle (14.02,-2.08);
\fill[sea] (14.02,-2.54) rectangle (14.52,-2.08);
\node[font=\sffamily\bfseries\small,text=white] at (12.27,-2.31) {7};
\node[font=\sffamily\bfseries\small,text=white] at (14.27,-2.31) {1};
\node[sm,text=ink,anchor=west] at (10.54,-3.17) {Two neutral};
\fill[ink] (10.54,-3.86) rectangle (12.50,-3.40);
\fill[ink] (12.54,-3.86) rectangle (14.52,-3.40);
\foreach \x in {11.52,13.52}{\node[font=\sffamily\bfseries\small,text=white] at (\x,-3.63) {4};}
\node[sm,anchor=west,text=ink,font=\sffamily\bfseries\small] at (10.54,-4.60) {Both totals are eight.};
\node[sm,anchor=west] at (10.54,-5.01) {Equal at every tick.};
\end{tikzpicture}}
\caption{With $d=2$, $z_{01}=1$, other entries zero and target $10$, repeat $01\,0\,10\,001\,00$. The negative root briefly reaches two items in each cycle. The other roots accumulate permanent items. The two starts in panel B give identical total traces even on other inputs.}\label{fig:roots}
\end{figure}

\emph{Why the two signs cancel.}
For a finite word $v$ let $T_s(v)$ denote the final total from root $s\in\{+,-,0\}$, with $0$ denoting the neutral root. The function $T_0$ is the same in every system, since no neutral item can visit an address. Then
\begin{equation}\label{eq:roots}
                  T_+(v)+T_-(v)=2T_0(v).
\end{equation}
Figure~\ref{fig:roots} illustrates the identity. A partial cycle contributes equal totals from the three roots, including after the penultimate step. Over a full cycle, the two signs either both become neutral or return as opposite signs. Given final bit $a$, the numbers of new permanent items for positive, negative and neutral endings are $2+a,a,1+a$, respectively. The mean is preserved. Induction on the number of full cycles gives~\eqref{eq:roots} for every suffix.

Fix one test word and population, including possible starts inside any check. Every initial item has at most one active descendant at each step. Up to its first address, this line is independent of $j,z$ since only the address transitions depend on them. An initial check type already names its own remaining suffix. Either the line never visits an address, or its first visit is at some time $0\le t<P$. The latest possible visit starts inside a check with $\ell\le d$ target bits left. A successful match takes $\ell+(d+1)+2$ steps to reach a root and $d$ more to reach the address, at most $3d+3=P-1$ steps. Any auxiliaries emitted before this visit have identical behavior in the two systems.

Number the input bits from time zero. A first visit at time $t$ can affect a total only if bits $t+1,\ldots,t+d$ equal $j$, the next $d+1$ bits are $0^d1$ and both final steps are executed. The delimiter has no nonempty proper border, so its occurrences are separated by at least $d+1$ positions. Across \emph{all} targets $j$ there are at most $\lceil P/(d+1)\rceil=4$ possible pairs $(t,j)$ in this experiment.

For such a pair let $c_i$ count the first visits to $U_i^+$ at $t$ minus the first visits to $U_i^-$ at $t$. Then $\sum_i|c_i|\le p$. Until time $t+2d+4$ the contribution of this group agrees with the reference. At that time and after any further prefix $v$, the difference contributed by this group is
\[
                    (c\cdot z)\bigl(1+T_+(v)-T_0(v)\bigr).
\]
Indeed, a nonzero sign after the address contributes one extra or one fewer permanent item on return and starts the suffix at the corresponding root. Equation~\eqref{eq:roots} makes the two deviations opposite even if the suffix revisits the hidden table. It suffices to make every recorded $c\cdot z$ vanish. This argument also covers infinite test words by considering all their prefixes.

Follow the transcript of a deterministic algorithm on the reference system. For each $j$, collect the $r_j$ coefficient vectors recorded for it. They must separate all $2^m$ binary vectors under dot products. Otherwise subtract two indistinguishable vectors and choose the sign of the difference so that some $z_i=1$. This alternative gives exactly the reference transcript, by induction on the successive queries, despite its different answer. For each $c$, the dot product on binary vectors ranges over at most $p+1$ integers. Thus $(p+1)^{r_j}\ge2^m$. Each experiment contributes at most four records, giving at least $m^2/(4\log_2(p+1))$ experiments. For $n\ge29$ take the largest $d$ that fits and pad with isolated fixed types. Then $m=\Theta(n)$.

\paragraph{Removing the deletion with three successors.}
\begin{proposition}\label{prop:three}
For two persistent binary matrices with at most three ones per column, deterministic agreement testing with at most $p$ initial items requires $\Omega(n^2/\log(p+1))$ experiments, even if they report entire total traces.
\end{proposition}
\begin{proof}
Keep the phases, signs and address rules above. Remove $C,D$. In the penultimate step simply advance the active item. In the last step return it to its root and emit, independently of the bit, two distinct permanent items $H,H'$ for a positive ending, just $H$ for a neutral ending, and nothing extra for a negative ending. This uses $8m+5d+6$ types with no zero column. The reference still grows from every active item. When $z_i=1$, the successful cycle from the negative root stays at one forever, whereas $0^\omega$ forces growth. For a partial cycle all three totals are one. At its end the emission counts are $2,1,0$, so~\eqref{eq:roots} and the same deviation formula hold for every suffix. The bound of four records per experiment is unchanged. The same separation argument gives the result.
\end{proof}
The third child is used at the positive ending. For $k=2$ without deletion, Theorems~\ref{thm:persist} and~\ref{thm:access} give $\Omega(n\log n+n^2/p)$ for global decision, leaving a gap for intermediate budgets.

\subsection{Measuring the response rows}

Return to the basis of rows $r_w$ from Section~\ref{sec:fast}. We must learn at most $2n$ extension rows. A measurement of one row $y$ is the exact integer $yx$ for an allowed $x$. We will use several threshold queries to obtain it. Order the surviving tables by the predicted measurement, with one entry per table. Ask for the true measurement at the upper median and at one above it, skipping the threshold zero. Equality gives the measurement and each strict side leaves at most half the tables. Keep only consistent tables and finish this measurement before changing the experiment. Thus $M$ adaptively chosen measurements cost at most $2M+2\log_2 L$ comparisons, where $L\le D^{2n}$ is the initial number of tables. We first count measurements. Section~\ref{app:exp} gives an implementation.

\emph{Counting whole histories of possible values.}
Fix one command and one column. Along the actual run, let $r_1,\dots,r_t$ be its successive parent rows, $t\le n$. Write $C_j$ for the list of candidate columns before the $j$th extension. On learning the true coordinate $y_j$, keep
\[
           C_{j+1}=\{c\in C_j:r_jc=y_j\}.
\]
Each list is nonempty because the true column survives. Put $D_j=|\{r_jc:c\in C_j\}|$. The lists may contain columns with up to $k$ ones. We claim
\begin{equation}\label{eq:potential}
             \prod_{j=1}^t D_j \ \le\ \binom{n+kt}{n}.
\end{equation}
Choose one representative in $C_j$ for each distinct value at step $j$. Map a tuple of representatives $(c_1,\ldots,c_t)$ to their sum. To see that this map is injective, take the first index $j$ where two tuples differ and apply $r_j$ to both sums. Earlier summands coincide. The two summands at $j$ give different values. All later summands belong to $C_{j+1}$ and hence give the same value $y_j$. The sums are different. Each sum has nonnegative integer coordinates and total at most $kt$, proving~\eqref{eq:potential} by counting weak compositions with slack. The proof fixes a single realized history, so adaptive row selection poses no problem.

Return to indexing by position $i$ within each extension. Since $\binom{n+kn}{n}\le(e(1+k))^n$, summing the logarithms for the $2n$ column lists gives
\begin{equation}\label{eq:sumdigits}
                \sum_{\text{extensions}}\sum_{i=1}^n\log_2 D_i
                   =O(n^2\log(k+1)).
\end{equation}
We know the alphabets before measuring each row. The history is used only to bound their total cost. In particular the bound is $O(n^2)$ for every fixed $k$.

\emph{Separating a block.}
For $b$ positions with known finite alphabets of sizes $D_i$, there exist
\begin{equation}\label{eq:subset}
                 O\!\left(\frac{b+\sum_i\log D_i}{\log(b+1)}\right)
\end{equation}
subset sums that distinguish all vectors in their Cartesian product. This is a detecting-matrix argument~\cite{cantor,lind}. First measure positions with $D_i>b$ separately, charging one measurement to each such $\log D_i/\log(b+1)$. For the rest take independent uniform subsets, retaining the original $b$ in the sample size. A difference vector with $r$ nonzero coordinates survives one sum with probability at most $\binom r{\lfloor r/2\rfloor}2^{-r}$. Indeed, complement the choices at negative entries. Subsets attaining a prescribed sum of positive numbers form an antichain, which meets a uniformly random maximal chain at most once. Each subset of size $i$ occurs in that chain with probability $1/\binom ri$.

For $1\le r<\sqrt b$ this probability is at most $1/2$ and the number of distinct differences is at most $\sum_{1\le r<\sqrt b}\binom br b^{2r}=\exp(O(\sqrt b\log b))$. For $r\ge\sqrt b$ the probability is $O(b^{-1/4})$, at most $(b+1)^{-1/8}$ for sufficiently large $b$, and there are at most $\prod_i D_i^2$ differences. A union bound using a sufficiently large constant in~\eqref{eq:subset} handles both ranges, since $\sqrt b\log b=o(b/\log b)$. For bounded $b$ measure the individual coordinates. The separating family can be found by exhaustive search. Section~\ref{app:exp} gives a faster construction.

For $p\le n^2$ split each row into blocks of size $b=\min(p,n)$, padding the final block with known zeros. Each subset sum uses at most $p$ items, one of each chosen type. The padded row has at most $2n$ positions and $\log(b+1)\ge\frac12\log(p+1)$. Summing~\eqref{eq:subset} by~\eqref{eq:sumdigits} costs $O(n^2\log(k+1)/\log(p+1))$ measurements. For $p>n^2$, take independent coefficients uniform on $\{0,\ldots,\lfloor p/n\rfloor\}$ for all $n$ positions at once. Fixing all but one differing coordinate bounds a collision by $1/(1+\lfloor p/n\rfloor)$. Since $1+\lfloor p/n\rfloor>p/n>\sqrt p$, its reciprocal has logarithm $\Omega(\log(p+1))$. A union bound over pairs gives $O(1+\sum_i\log D_i/\log(p+1))$ measurements per row. Together with the median cost this gives the uniform deterministic upper bound
\[
 O\!\left(nk\log(1+n/k)+\frac{n^2\log(k+1)}{\log(p+1)}\right).
\]
For fixed $k$ this proves the upper bound in Theorem~\ref{thm:population}. Under persistence with fixed $k\ge3$, Proposition~\ref{prop:three} supplies the $n^2/\log(p+1)$ term and Theorem~\ref{thm:persist} supplies $n\log n$. Together they match the upper bound for every $p\ge1$.

\paragraph{Small systems.} For Corollary~\ref{cor:paths} and Theorem~\ref{thm:access}, a specified type $B$ can stay fixed or produce $A+B$ under both letters, with $A$ fixed. A third, isolated type supplies a deletion if required. Thus at least one query is needed for $n\ge3$. For $n=2$ with one deletion, repeating the deleting matrix always gives a bounded run since its square is zero or itself.

For global agreement, even two types require a query under the one-erasure promise. Let $A$ be deleted by $0$ and fixed by $1$. If $B$ is fixed by both letters all runs are bounded. If instead $B$ produces $A+B$ on both, the total from $B$ stays at two after the first tick under $0^\omega$ and grows under $1^\omega$. Pad with fixed items. This covers every bounded range of $n\ge2$ in the asymptotic lower bounds, uniformly for $2\le k\le n$ and $p\ge1$. Under persistence compare two fixed types with the system in which $1$ instead sends $B$ to $A+B$. Only the first has agreement, so one query is necessary even at error $1/3$.

\subsection{Deterministic recovery in single exponential time}\label{app:exp}
Fix $k$. This subsection proves the $2^{O_k(n)}$ time bound in Theorem~\ref{thm:population}. Only the choice of measurements changes. First replace $p$ by $\min(p,2^n)$, since beyond this point the $n\log n$ term dominates. The distinction between $p\le n^2$ and $p>n^2$ below refers to the new value. Use blocks of at most $B_*=\max(1,\lfloor n/\log_2(n+1)\rfloor)$ positions. When $p\le n^2$, use $b=\min(p,B_*)$. We still have $\log(b+1)=\Omega(\log(p+1))$ uniformly, and padding costs fewer than $n$ extra positions per row. When $p>n^2$, apply the integer construction separately to blocks of size $B_*$, using the same coefficient range. The additive cost of one measurement per block is $O(n\log n)$ over all rows.

For each block there are at most $D^{B_*}=2^{O_k(n)}$ candidate vectors and at most their square in distinct differences. To find binary measurements, take one copy of each nonzero difference $u$ among the remaining coordinates after individually measuring the large alphabets. Put $\rho_u=2^{-r}\binom{r}{\lfloor r/2\rfloor}$ for $r=|\supp(u)|$. Choose the least $M$ with $\sum_u\rho_u^M<1$. For $r\ge\sqrt b$ the proof of Theorem~\ref{thm:fast} gives $\rho_u\le r^{-1/2}\le b^{-1/4}$. Together with the counts of differences in the proof of~\eqref{eq:subset}, this bounds $M$ by the order in~\eqref{eq:subset} once $b$ exceeds an absolute constant. For smaller $b$ the remaining alphabets have size at most $b$, so there are $O(1)$ differences, each with $\rho_u\le1/2$, and $M=O(1)$. If no difference remains then $M=0$. With $h$ measurements left, enumerate all masks and choose one for which the surviving differences satisfy
\[
              \sum_{\text{surviving }u}\rho_u^{h-1}
                 \ \le\ \sum_{\text{current }u}\rho_u^h .
\]
Averaging guarantees such a mask. At $h=0$ the sum, now the number of survivors, is below one, so no difference survives. There are at most $D^{2B_*}=2^{O_k(n)}$ differences, hence $M=O_k(n)$ by $\rho_u\le 1/2$, and all terms have a common denominator of $O(n^2)$ bits.

For integer coefficients in $\{0,\ldots,A\}$, $A=\lfloor p/n\rfloor$, charge each difference to its last nonzero coordinate. Choose coefficients in order. Each difference charged here forbids at most one integer, found by solving its linear equation. Sort the forbidden values in range. A single scan finds a missing value or, if all occur, one of least frequency. No loop over the whole range is needed. At most a $1/(A+1)$ fraction survive each measurement. Since $p>n^2$, we have $(A+1)^2\ge p+1$ by integrality. Thus $O(1+\sum_i\log D_i/\log(p+1))$ measurements per block suffice.

During a block, keep the multiplicity of each vector as the product of the counts in its individual lists. Threshold replies may couple positions within this block, so filter whole vectors until the block is known. Restricting each column to its known value then restores a product of lists. Measurements use no other block. One can therefore select each median by enumerating only block vectors with their multiplicities. A threshold of zero is again omitted. Exact arithmetic needs polynomial bit length. This gives deterministic recovery in $2^{O_k(n)}$ time, with an additional cost for reading the budget if needed.

\section{Exact learning costs without deletion}\label{sec:pad}
The path-count application also distinguishes two uses of the erasing column. The following result removes it entirely from the learning problem.

\begin{theorem}[Persistent path counts]\label{thm:pad}
For two persistent binary matrices with at most $k$ ones per column, $2\le k\le n$, the randomized threshold cost of learning all finite totals at error $1/3$ is $\Theta(nk\log(1+n/k))$. The upper bound uses binary starts and the lower bound allows arbitrary starts. For fixed $k\ge2$ and a population cap $p$, deterministic recovery costs $\Theta(n\log n+n^2/\log(p+1))$.
\end{theorem}
\begin{proof}
The upper bounds are already proved. To simulate a system with at most $r\ge2$ children per column, add $r$ new, individually fixed types. Complete each original column to exactly $r$ distinct children by appending as many distinct new types as necessary. Let $P_t$ denote the total in the persistent system and $Q_t$ the original total starting from the restriction to original types. The original coordinates evolve unchanged. Even with initially occupied new types,
\begin{equation}\label{eq:pad}
                     P_{t+1}-P_t=(r-1)Q_t .
\end{equation}
Thus a full trace of $Q$ and the known $P_0$ determine $P$. Conversely two consecutive totals of $P$ recover $Q_t$ exactly, using either letter for the extra step. From a correct learned table for $P$ we can therefore decide agreement in the original finite family. Enumerate its members, complete each one, and compare totals with the learned table by row closure on the direct sum~\cite{kiefer}. A match exists on success and all matches give the same original totals.

For $n\ge512$ use the inner-product family in dimension $n'=\lfloor n/2\rfloor$ with $r=\min(k,n')$, padding further with fixed types if needed. Every threshold test on $P$ still compares separate scores by~\eqref{eq:separate}, since $P_t$ is a sum of prefix totals times $r-1$, plus $P_0$. Lemma~\ref{lem:real} gives the lower bound since $n'r\log(1+n'/r)=\Theta(nk\log(1+n/k))$.

For the other term use $r=2$ on the construction of Appendix~\ref{sec:budget} in dimension $n-2$. A full trace there simulates any threshold test on the completed system with the same population cap. The deterministic $\Omega(n^2/\log(p+1))$ lower bound follows. For $2\le n<512$ the persistent pair in the small-systems argument of Appendix~\ref{sec:budget} suffices.
\end{proof}
The transformation preserves information about totals through their \emph{increments}. Constant positive increments already give unbounded totals. This explains why the reduction does not transfer the full lower bound to global agreement.

\section{A linear test for agreement at every start}\label{sec:graph}
Monoid finiteness is decidable in polynomial time for nonnegative integer matrices~\cite{jpb} and in PSPACE for rational ones~\cite{finite}. Jungers~\cite{jungers} tests for a bounded run. We compare all schedules at each start. By Theorem~\ref{thm:lasso}, each attainable verdict admits an ultimately periodic witness.

Assume persistence. Form a directed graph with one vertex per type and an edge $i\xrightarrow{a}j$ whenever $(M_a)_{ji}>0$. If command $a$ produces at least two successors from $i$, mark every edge for that pair $(i,a)$. Two copies of the same type also count as a split. A cycle is \emph{productive} if at least one of its edges is marked.

Let $R$ be the set of types that can reach a productive cycle, including the types on the cycle itself. Write $S$ for its complement. On $R$ form the graph $D_0$ by retaining only unmarked edges with both endpoints in $R$. We can construct all three objects directly from the command tables.

\begin{theorem}[Graph characterization]\label{thm:graph}
In a persistent system, the trajectories from each initial state agree on boundedness if and only if both conditions hold.
\begin{enumerate}[label=\textup{(\roman*)}]
\item For every $i\in R$, each command produces at least one successor in $R$.
\item The graph $D_0$ is acyclic.
\end{enumerate}
When both conditions hold, the outcome depends only on the initial support.
\begin{equation}\label{eq:fate}
 \boxed{\displaystyle Y(x,\alpha)=\mathbf 1\{\supp(x)\subseteq S\}
              \quad\text{for every word }\alpha\in\A^\N.}
\end{equation}
Let $b$ be the largest column sum. If $x$ is supported on $S$, then $\size{x_t}\le b^{|S|}\size{x}$ for all $t$. Otherwise, writing $x(R)=\sum_{i\in R}x_i$, we have
\begin{equation}\label{eq:rate}
 \size{x_t}\ \ge\ \size{x}+x(R)\left\lfloor t/|R|\right\rfloor .
\end{equation}
The second case necessarily has $|R|>0$.
\end{theorem}
\begin{proof}
\emph{Characterizing growth.} From any $i\in R$, follow a path to a productive cycle and repeat the commands along the cycle. At each split, track one child on the chosen path. Persistence ensures that every other child leaves at least one descendant regardless of subsequent commands. Each circuit therefore increases the population by at least one. This construction uses a single command for the entire population at each step.

Conversely, $S$ is closed under every action. In its induced graph a marked edge cannot lie within a strongly connected component, since a return path would create a productive cycle. Along a lineage each split therefore enters a new component. There are at most $|S|$ splits on any lineage. In the finite descendant tree through time $t$, suppress all unary vertices. Its branching factor is at most $b$ and its depth at most $|S|$. This proves the uniform upper bound. We have proved, without assuming (i) or (ii), that $R$ is exactly the set of types permitting unbounded growth.

\emph{Necessity.} If (i) fails, one command sends a single item of $R$ entirely into $S$. Every continuation is then bounded. If (ii) fails, start at a vertex of an unmarked cycle in $D_0$ and repeat its commands. The population stays at one. In either case the starting type belongs to $R$, so the preceding construction also gives an unbounded run from that same item.

\emph{Sufficiency.} For each initial item in $R$, use (i) to track one lineage that remains in $R$. These lineages are distinct even when their types coincide. In any block of $|R|$ steps, each lineage must split at least once. Otherwise it would trace $|R|$ consecutive edges of $D_0$ and repeat a vertex, contradicting (ii). Each split adds at least one item, and no other update can reduce the population. Summing over disjoint blocks gives~\eqref{eq:rate}. Together with the upper bound on $S$, this proves~\eqref{eq:fate}.
\end{proof}

\paragraph{Tightness of the growth bound.}
For any $r\ge1$, put $r$ live types on a directed cycle. Every action advances one step. Only the final edge emits a record, retained forever. From the first type the population is exactly $1+\lfloor t/r\rfloor$. Distinct actions can write records of different permanent types. The lower bound is attained even though the sequence of record types can vary at every tick.

\paragraph{Computing a certificate or a counterexample.}
Compute the strongly connected components of the full graph. For each marked edge whose endpoints lie in the same component, add its tail to a common reverse-search queue. The vertices reached by following incoming edges, including the seeds, form $R$. Scan the columns for (i) and topologically sort $D_0$ for (ii). If both checks pass, the partition and the ordering certify the conclusion. Otherwise use the offending vertex or a vertex of the unmarked cycle as the initial item. A path to an internal marked edge and a return path within its component supply the growing schedule. The bounded schedule either exits to $S$ and repeats any action, or follows the unmarked cycle.

With $m$ nonzero matrix entries across the action tables this takes $O(n+m)$ graph operations after input scanning. Only multiplicities zero, one and at least two must be distinguished. Simple paths and cycles give a prefix of length at most $n$ and a nonempty period of length at most $n$ for each witness. The algorithm does not enumerate supports.

\section{Separating the cost of growth from the cost of agreement}\label{app:reduction}

We complete the proof of Theorem~\ref{thm:equiv}. For two persistent binary matrices
with at most $k$ ones per column, let $A(n,k)$ and $F(n,k)$ denote the
randomized query costs of global agreement and monoid finiteness,
respectively. Both allow arbitrary initial multiplicities, arbitrary
finite words and error $1/3$. We show that $A(n,k)=\Theta(F(n,k))$
uniformly for $2\le k\le n$. A productive cycle gives products with
unbounded column sums. Without one, Theorem~\ref{thm:graph} bounds
all column sums, so only finitely many integer products occur.
Thus finiteness means that no type is live.

The reduction uses words of lengths $L=n(k^{n+1}+1)$ and $L+1$
in addition to the simulated queries, whose lengths are unrestricted.
For $k=n$, $L=n^{\Theta(n)}$ even though $k^{n+1}+1$ has only
$O(n\log n)$ bits. We do not obtain an equivalence for polynomial
word lengths. For growing $k$ the lower bound $\Omega(n\log n)$ and
upper bound $O(nk\log(1+n/k))$ leave open whether general persistent
decision is cheaper than recovery. 

\begin{proof}[Proof of the general equivalence in Theorem~\ref{thm:equiv}]
For the general reduction put $H=k^n$ and $L=n(kH+1)$.
Test $0^L$ from each type at threshold $kH+1$, calling the positives
$P$ and the others $S$. If agreement holds these are exactly the live
and nonlive types by~\eqref{eq:rate} and the bound on $S$.
For each type $i$ and letter $a$, also test $a0^L$ at the same
threshold. Require a positive answer exactly for $i\in P$.
This is necessary under agreement. Even without agreement, passing
these tests makes $S$ closed because a child in $P$ would give a
positive test. A unary transition from $P$ must stay in $P$.

Check monoid finiteness on $S$, padding to $n$ types with isolated
fixed types. Simulate a query by subtracting the known fixed mass
from its threshold and restricting its start to $S$. Nonpositive
thresholds and empty starts are immediate. Reject if the monoid
is infinite. Otherwise every item in $S$ stays below or at $H$,
so a positive $a0^L$ test from $P$ requires a child in $P$.
No nonlive type could have passed the original threshold. Thus $P$
is exactly the live set and only the unary cycle test remains.
Use independent constant repetition and majority vote to run both randomized subroutines with error at most $1/12$.
This gives $A(n,k)\le O(F(n,k)+n\log n)$.

Conversely, a positive $0^L$ test proves infiniteness. With all
tests negative, finiteness is equivalent to agreement by the same
bounds. Hence $F(n,k)\le A(n,k)+n$. The reference and alternatives
in Theorem~\ref{thm:persist} also give $F(n,k)=\Omega(n\log n)$
uniformly in $k$, which absorbs the overhead.

\end{proof}

\paragraph{When nonlive types are scarce.}
Suppose at most $s$ types are nonlive, $2\le s\le n$, and let
$r=\min(k,s)$. If $|S|>s$ the tests already refute agreement, since on
a yes-instance $S$ is the nonlive set. Otherwise pad the closed
subsystem to just $s$ types. The resulting decision cost is
$O(n\log n+F(s,r))$, hence $O(n\log n+sr\log(1+s/r))$ by recovery.
For $s\le\sqrt{n\log n}$ the cost is therefore $\Theta(n\log n)$ for every
$k$, by Lemma~\ref{lem:live-lower}. Recovery retains its full cost since the
all-live family still qualifies. The short words of the all-live algorithm
need not suffice for this reduction.

\paragraph{Finite checks.}
The script \texttt{anc/live\_reduction.py} uses the support graph as the
finiteness oracle. It checks the deterministic implications on every
pair of persistent binary tables at $n=2,3$ and 1,600 seeded larger
instances. It also tests the unary learner separately, including on
inputs where the reduction could stop early. On these 119,330 tests
one run per instance with the original small-weight cutoff gave 206
incorrect cycle decisions and 116 aborts (\texttt{-{}-baseline}).
Increasing that cutoff by 20 trials and adjusting the trial cap accordingly
gave no errors or aborts on the same inputs. Neither run tests the
asymptotic probability guarantee.

\section{Deciding agreement from a table}\label{sec:cost}
For general nonnegative integer matrices we have the following classification. Integers are given in binary. The specified-state problem asks for agreement at a given input state.

\begin{theorem}[The complexity of outcome agreement]\label{thm:space}
Both problems belong to PSPACE for nonnegative integer matrices. Under persistence, the specified-state problem is PSPACE-complete even when the initial population consists of one item. Allowing exactly one zero column across all command matrices makes the global problem PSPACE-complete. Both hardness results hold with just two $0$--$1$ matrices having at most two ones per column.
\end{theorem}

\subsection{Finite witnesses}\label{sec:lasso}
An ultimately periodic schedule $uv^\omega$, or \emph{lasso}, executes a finite prefix $u$ and repeats a nonempty block $v$ forever. The two finite words determine the entire schedule. We now allow signed affine updates $f_a(x)=M_ax+b_a$ on $\Z^n$, where boundedness is equivalent to visiting only finitely many states. This includes nonnegative population models on their forward-invariant domains.

\begin{theorem}[Finite witnesses]\label{thm:lasso}
At each initial state, every attainable outcome has a lasso witness. Restricting to ultimately periodic words therefore preserves agreement at every start.
\end{theorem}
\begin{proof}
A bounded trajectory repeats a state. Repeat the nonempty block between the two visits after the prefix to the first visit.

For the other direction put $z=(x^{\mathsf T},1)^{\mathsf T}$ and use the matrices
$A_a=\left(\begin{smallmatrix}M_a&b_a\\0&1\end{smallmatrix}\right)$.
Let $V$ be the rational span of $\{A_u z:u\in\A^*\}$. The generating matrices preserve $V$. If some run is unbounded, the semigroup of their restrictions to $V$ is infinite, since its orbit of $z$ is infinite.

The matrix semigroup theorem of McNaughton and Zalcstein~\cite{mz} states that a finitely generated matrix semigroup in which every element has finitely many distinct positive powers is finite. Thus some nonempty word $v$ has infinitely many distinct powers on $V$. Choose a basis of $V$ from the reachable vectors. If every basis vector had a finite orbit under $A_v$, the images of this finite basis would give only finitely many linear operators. Hence some reachable basis vector $A_u z$ has infinite orbit under $A_v$. The trajectory under $uv^\omega$ is unbounded already at its block boundaries.
\end{proof}

\subsection{A polynomial-space search}
Consider a period product $B$ and a nonnegative vector $y$ reached at its start. In the directed multigraph of $B$ put $B_{ji}$ edges from $i$ to $j$. Keep only vertices reachable from $\supp(y)$, including paths of length zero. Call a strongly connected component cyclic if it contains a directed cycle. The next lemma is the single-matrix version of the finite-ambiguity test~\cite{weber}.

\begin{lemma}\label{lem:powers}
The sequence $B^\ell y$ is bounded exactly when each cyclic component is a simple directed cycle of unit multiplicities internally, and no directed path joins two distinct cyclic components.
\end{lemma}
\begin{proof}
Matrix powers count walks with multiplicities. Inside a cyclic strongly connected component that is not a simple unit cycle, some vertex has two distinct internal outgoing edges, possibly parallel. Complete each edge to a closed walk at the vertex and repeat the two walks to equal length. Independent choices between the two equal-length blocks give exponentially many walks. A path between distinct cyclic components gives at least linearly many walks along a subsequence of lengths. Follow one cycle for $j$ blocks, use a chosen connecting path, then follow the other for $\ell-j$ blocks, using a common multiple of the two cycle lengths as block length. Choose the connector to leave the first component on its first step and enter the second on its last. These walks are distinct, and a common prefix from the support reaches their start.

Conversely, each walk visits at most one cyclic component. Its parts outside that component have bounded length and finitely many choices. Once those parts, the entry point and the total length are known, the internal unit cycle allows at most one walk. Walks that avoid cycles have bounded length. The resulting bound is independent of $\ell$.
\end{proof}

Apply the lemma at block boundaries. Finitely many intermediate products within the period take a bounded set to a bounded set. Only the support after the prefix and the period matrix with entries capped at two matter. Nonnegative addition and multiplication commute with capping when the result is capped as well. A reachable support has a prefix of length less than $2^n$. A nonempty capped product has a representative of length at most $3^{n^2}$, by deleting repeated partial products while retaining a nonempty word.

Guess a prefix support by simulating commands from the initial support. Guess the nonempty period one letter at a time, storing its capped product. The counters and the graph test use polynomial space. For disagreement, guess two such schedules of opposite verdicts. Theorem~\ref{thm:lasso} proves completeness. For global disagreement first guess the initial type using Lemma~\ref{lem:unit}. Nondeterministic polynomial space equals PSPACE~\cite{savitch}, which is closed under complement.

\subsection{Hardness at a specified state}
We reduce from intersection nonemptiness for a nonempty list of complete deterministic finite automata (DFAs) with a common binary alphabet~\cite{dfa,kozen}. A general finite alphabet can be coded by equal-length bit blocks, rejecting unused codes and incomplete blocks. Use disjoint copies of DFA states as types. Write $\delta$ for their transition functions. Commands $0,1$ advance all copies on the same bit. A third command $\#$ tests acceptance.

For the persistent construction, after an initialization phase there is one item in each DFA start state and a clock $K$. Let $G$ be permanent storage, and let $F$ be a failure type. The following table specifies every subsequent transition.
\[
\begin{array}{c|cc}
 & \text{bit }b & \#\\\hline
 q & \delta(q,b) & G\ \text{if accepting, else }F\\
 K & K+G & G\\
 G & G & G\\
 F & F+G & F+G
\end{array}
\]
A word with no tests accumulates one item of $G$ per tick. At the first test, any rejecting DFA produces an $F$, which generates new items forever. If all DFAs accept, the test leaves only inert items. Testing immediately after initialization covers the empty word. Hence both outcomes are attainable from the designated state exactly when the automata accept a common word.

To start from a single item, use a balanced binary tree of new types. Every command expands an internal node to its two children, with the required items as leaves at a common depth. Pad to a power of two with distinct inert items. This uses polynomial size and no deletion.

\subsection{Global hardness with a single deletion}
Modify the construction so the clock is the only type capable of sustaining growth. With no clock, no initial population can grow indefinitely. In this version $F$ persists without splitting, $G$ is cleared on a test, and the clock launches a fresh batch of DFA computations on each test.
\[
\begin{array}{c|cc}
 & \text{bit }b & \#\\\hline
 q & \delta(q,b) & G\ \text{if accepting, else }F\\
 K & K+G & K+T\\
 G & G & \varnothing\\
 F & F & F
\end{array}
\]
Here $T$ is the root of a depth-$d$ binary tree with DFA starts as leaves, padded by distinct always-accepting dummy automata. An internal node splits on a bit and becomes $F$ on a premature test. For a single DFA the root can be its start state and $d=0$. The only zero column is the test on $G$.

If there is a common word $w$, repeating $\#0^d w$ from one clock keeps the population bounded. The initialization consumes the first $d$ bits, every batch passes the next test, and the resulting garbage disappears at the following test. Repeating a bit forever is unbounded.

If there is no common word, any run with a clock and finitely many tests eventually accumulates garbage forever. With infinitely many tests, every interval between consecutive tests contributes at least one permanent $F$, either from a premature test or from a rejecting DFA. Thus every state containing a clock is doomed to grow. Without a clock, trees expand only to a bounded depth and all other items have at most one successor. This covers even malformed initial batches. Global disagreement is therefore equivalent to intersection nonemptiness.

\paragraph{Two commands suffice.}
Let $T_b(i)$ denote the original offspring of type $i$ under command $b$. For each type introduce a waiting copy $i'$. The binary rules are
\[
\begin{array}{c|cc}
  &0&1\\\hline
 i&i'&T_{\#}(i)\\
 i'&T_0(i)&T_1(i)
\end{array}
\]
All outputs of $T_b$ are ordinary types. This codes $\#,0,1$ by $1,00,01$ respectively. From an ordinary initial item every infinite bit stream decodes uniquely with delay at most two. Intermediate steps only relabel items. From a waiting item the first step leads to an ordinary population. In the no-common-word case of the deletion construction this step preserves whether a clock is present, independently of the bit. Thus no waiting item introduces spurious disagreement, and Lemma~\ref{lem:unit} covers mixed phases. The unique deletion remains unique. Each column has at most two children, with no repeated child. Closure under complement proves the hardness claims in Theorem~\ref{thm:space}.

The complexity gap comes from the freedom to choose a counterexample. To refute global invariance under persistence, one can start directly at a type that violates a graph condition. From a prescribed start, a single word may have to satisfy many descendants at once.

\section{One return path and the cost of locating a threshold}\label{app:offset}
We prove Lemma~\ref{lem:offset} of Theorem~\ref{thm:persist}. For large $n$ take the largest $m=2^d$ with $11m-1\le n$, so $m=\Theta(n)$ and we may assume $m>4d+5$. The family has two commands, the bits $0,1$. Every item has one or two distinct children. Every unspecified transition sends the item to a fixed type $G$.

\paragraph{Transition table.}
In the following table $A_u,N_u$ denote tree nodes with prefix $u$. The fixed state $G$ has one copy of itself as its only child. Let $Q_v$ be the checker still waiting for suffix $v$, with $Q_\epsilon=A_\epsilon$. For an input bit $a$, unlisted transitions of these types go to $G$.
\begin{center}\small
\begin{tabular}{@{}lll@{}}
\toprule
Start & Condition & Children\\
\midrule
$X_u$, $X\in\{A,N\}$ & $|u|<d$ & $X_{ua}$\\
$A_i$ at a leaf & $a=1$ & $N_\epsilon+G$, or $N_\epsilon+Q_{j1\,0^{2m}1}$ in $(i,j)$\\
$N_h$ at a leaf & $a=1$ & $D_{2m-r_h}$\\
$Q_{av}$ & matching bit $a$ & $Q_v$\\
$D_\ell$ & $a=0,\quad 0<\ell<2m$ & $D_{\ell-1}$\\
$D_\ell$ & $a=0,\quad -m<\ell\le0$ & $D_{\ell-1}+G$\\
\bottomrule
\end{tabular}
\end{center}

\paragraph{The two trees.}
Use two complete depth-$d$ binary trees $A,N$, each reading the next bit to follow the corresponding edge. At leaf $i$ of the address tree $A$, a $1$ produces the root of the offset tree $N$ and one further item. In the reference this item is $G$. In alternative $(i,j)$ only this one column changes, replacing $G$ by a checker for
\[
                        j\,1\,0^{2m}1 .
\]
Include the same checkers in every system, one per nonempty suffix of these strings over all $j\in J$. Each matched bit advances to the next suffix, the last match returns to the root of $A$, and any mismatch goes to $G$.

\paragraph{The offsets.}
At leaf $h$ of $N$, a $1$ sends the item to $D_{2m-r_h}$. Include $D_\ell$ for $-m\le\ell<2m$. Reading $0$ with $\ell>-m$ sends $D_\ell$ to $D_{\ell-1}$ and emits one extra $G$ if $\ell\le0$. All other counter transitions go to $G$. Thus the first $m$ zeros after entry from $N$ emit nothing. Exactly $2m$ zeros emit $r_h$ items and a following $1$ stops the counter. No visit emits more than $m$ items. The two trees use $4m-2$ types, the checkers $4m$, the counters $3m$, and $G$ one. Pad with isolated fixed types.

In the reference, even an initial checker can return to $A$ only once and each initial item has bounded progeny. In alternative $(i,j)$, repeating $i\,1\,j\,1\,0^{2m}1$ from the address root adds $1+r_j$ fixed items per repetition while restoring that root. The all-zero word stays bounded. Thus the reference has global agreement and every alternative fails it.

\paragraph{Direct starts and starts inside a checker.}
Fix a population, finite word and threshold $H$. Number bit positions from zero. For an initial item, the first visit to any address leaf is independent of the alternative and of $r$. A difference in totals requires that this leaf be $i$ and that the remaining input begin with $1\,j\,1\,0^{2m}1$. Until a successful return the checker contributes exactly one item, just like $G$.

An item initially outside $A$ can reach a leaf only by starting in a checker and returning to the root. A checker for $0^b1$, $0\le b\le 2m$, can return only on the first $1$. All other checkers require $v\,1\,0^{2m}1$ with $0\le |v|\le d$, hence allow at most $d+1$ further return times. Each time fixes the next address and the only possible target word. Charge at most $d+2$ exceptional pairs for these starts.

\paragraph{Why offsets from other words cannot be added.}
If no occupied address-tree start can complete a check, the preceding exceptions suffice. Assign any column and the empty interval. Otherwise let $t\in[0,d]$ be the first leaf position allowing such a check from an occupied start, and put $s=t+d+1$. The word has a $1$ at $t$, the $d$ bits of $j$ next, a $1$ at $s$, then $2m$ zeros and a $1$. This makes $t$ unique, since a later candidate within $[0,d]$ would require its second $1$ among the zeros. Examine the reference total.
\begin{itemize}
\item An item initially in $N$ can enter a counter only on a $1$ at position at most $d<s$. An earlier address visit can enter one only before $s$. In both cases the $1$ at $s$ stops any such counter before it emits anything, since $s\le2d+1<m$. A later visit directly from $A$ would need a $1$ inside the forced zeros. An item initially in a counter has a fixed index independent of $r$.
\item An initial checker for $v\,1\,0^{2m}1$ would need its marker at $|v|\le d<s$, so the $1$ at $s$ prevents completion. A checker for $0^b1$ can return only at the first $1$, at position $y\le t$. Its first leaf position $t'=y+1+d$ satisfies $d<t'\le s$. Entry would require a $1$ at $t'+d+1$, but $s+1\le t'+d+1\le s+d+1\le s+2m$. Even the case $y=0$, $t=d$ lands on the first forced zero.
\end{itemize}
Consequently if $w_i$ items directly reach address $i$ at $t$ and $W=\sum_i w_i$, the reference total is exactly $B+Wr_j$ for a constant $B$ independent of the entire offset vector. Here $W>0$ by the choice of $t$.

\paragraph{Repeated returns and the threshold interval.}
If at least $d$ bits follow the successful return, let $i^\prime$ be those next $d$ bits and exclude the single pair $(i^\prime,j)$. For all remaining pairs the returned item can split at most once more at an address, and its new offset branch can emit at most $m$ additional items. Persistence ensures that a returned item contributes at least the one fixed item it replaced. Thus the increase is $w_i\Delta$ with $0\le\Delta\le m+1$. The later offset may even use column $j$ again. No independence of $\Delta$ from $r$ is needed. Exclude at most $\sqrt m$ further pairs with $w_i>W/\sqrt m$. For all others a different answer requires
\[
                  \frac{H-B}{W}-\frac{m+1}{\sqrt m}\ \le\ r_j\
                   <\ \frac{H-B}{W}.
\]
This interval contains at most $4\sqrt m$ integers. The start and word fix $B,W,j$ and the exceptions. Only the interval additionally uses $H$. This proves the claimed property even for unbounded initial multiplicities and arbitrarily long finite words.

\section{Restricting the experiments}\label{app:access}
\subsection{Proof of Theorem~\ref{thm:access}}
\begin{proof}
Use Corollary~\ref{cor:paths} for the first row and Theorem~\ref{thm:population} with $p=1$ for the second upper bound. The $\Omega(n\log n)$ term with arbitrary multiplicities follows from Corollary~\ref{cor:paths} for existence, and Theorems~\ref{thm:ip} and~\ref{thm:persist} for global agreement. In every row a recovered table suffices for decision at $i$. Appendices~\ref{app:recovery-ub} and~\ref{app:recovery-lb} prove the capped recovery bound. For $p\le n^{1-\varepsilon}$ we have $\log(1+b)=\Theta_\varepsilon(\log n)$, so recovery supplies the matching upper bound for both decisions. The population lower bound follows below.

\emph{Any one state.}
Take $m=2^d$, $d\ge1$. From root $i$ a complete binary tree reads $d$ bits to an address $u$. Every leaf consumes one more bit, then waits $2d+1$ steps before reaching $R$. On either letter $R$ produces $R+C$ and $C$ stays fixed. In alternative $(u,j)$, where $j$ is a $d$-bit word, just leaf $u$ uses its extra step to enter a checker for $j0^d1$. If all $2d+1$ letters match, it returns to $i$ instead of reaching $R$. A mismatch joins the reference countdown with exactly the remaining delay. Thus every route has one item until the countdown ends.

Include the same checker and countdown states in every table. One state per nonempty remaining suffix suffices. There are at most $2m-2$ suffixes containing target bits and $d+1$ delimiter suffixes. Together with the tree and countdown this uses $O(m)$ states. Take $m=\Theta(n)$ fitting the budget and pad with fixed states. For one deletion add an isolated state deleted on $0$ and fixed on $1$. In the reference, every tree, checker or countdown start eventually reaches $R$, hence there is global agreement. In an alternative, repeating the successful route stays bounded from $i$, while choosing a different address forces growth.

For any initial item its first leaf visit, if any, is independent of the hidden pair and occurs after $t\le3d+1$ letters. A change requires that leaf's address and the block $j0^d1$ after the extra step. Otherwise the entire trace agrees with the reference. The delimiter $0^d1$ has no proper nonempty border, so its possible starting positions in this window are spaced by at least $d+1$. Thus at most $1+\lfloor(3d+1)/(d+1)\rfloor=3$ targets can matter. Each item tests at most one pair, so even a full trace distinguishes at most $\min(p,3m)$ of $m^2$ alternatives. Follow the reference transcript with the same coins on a uniform alternative. In $q$ queries the chance of a different transcript is at most $q\min(p,3m)/m^2$, and must be at least $1/3$. This proves the population bound and the second row.

\pagebreak[3]
\emph{Only the target state.}
Conformance testing assumes a reference automaton~\cite{kr}. Adapt the combination lock of black-box checking~\cite{peled}. Use $m$ successive match states starting at $i$, plus $R,C$ as above. Each step emits $C$ and advances on the correct bit of a hidden $m$-bit word, diverting to $R$ on a mismatch. On the final match the reference emits $C+R$ and the alternative only $C$. Only the reference grows on every input. For exactly one deletion add $Z$, set $C\mapsto C+Z$ on both letters and let $Z$ vanish on $0$ and persist on $1$. A successful match followed by $0^\omega$ is still bounded. All states are reachable. Fix the reference with word $0^m$. From $i$ all references give the same trace, matched by every alternative except possibly the one named by the first $m$ input bits. Even full traces thus require $2^m/3$ tests, with $m=n-2$ or $n-3$ when $m\ge1$. For $n=3$ with one deletion use the small systems in Appendix~\ref{sec:budget}.

\emph{Matching upper bound.}
Write $f(w)=\size{M_we_i}$ and $F(X,Y)=(f(xy))_{x\in X,y\in Y}$. Use the weighted W-method test pattern~\cite{kr}, building a hypothesis as we go. Maintain an invertible $r\times r$ matrix $H=F(X,Y)$, starting with $X=Y=\{\epsilon\}$. For $x\in X$, $|v|\le n-r$, letters $a$ and $y\in Y$, check
\[
            f(xvay)=F(\{xv\},Y)H^{-1} F(X,\{ay\}).
\]
If a test fails, append $xv$ to $X$ and $ay$ to $Y$. The nonzero Schur complement preserves invertibility. If all pass, the vectors $M_{xv}e_i$ span the reachable space. Indeed the $r$ vectors at $v=\epsilon$ are independent by invertibility, include $e_i$, and extending by one letter increases dimension until closure. By linearity the identity holds for every reachable prefix. Thus $F(\{w\},Y)$ updates on $a$ by right multiplication by $H^{-1}F(X,aY)$, with $aY=(ay)_{y\in Y}$. The coordinate at $\epsilon$ gives $f(w)$.

We use $O(r^2 2^{n-r})$ exact values at rank $r$, hence $O(2^n)$ in total. The median argument in Appendix~\ref{sec:budget} converts $M$ adaptive exact values into at most $2M+2\log_2 L$ thresholds over $L\le2^{2n^2}$ possible tables. Return any survivor, since all realize $f$. Each rank increase adds at most $n$ letters to the longest prefix and one to the longest suffix. Words have length $O(n^2)$ and direct enumeration takes $2^{O(n^2)}$ time.
\end{proof}

\subsection{Proof of Corollary~\ref{cor:classical}}
\emph{Upper bounds.}
Finite ambiguity from $i$ means a uniform bound on path counts from $i$ over all finite words. Finiteness of the matrix monoid is equivalent to bounded column sums over all products, since the entries are nonnegative integers. For the first two rows recover the whole table up to agreement on all finite totals. The extension of $r_\epsilon=\mathbf1^{\mathsf T}$ by each letter fixes the column sums, so any compatible table is persistent. Test for a reachable productive cycle in Appendix~\ref{sec:graph}, starting from $i$ or from any state, respectively.

With access only to $i$, recover its count function by Theorem~\ref{thm:access}. Choose a persistent survivor and test only for a productive cycle reachable from $i$ in that survivor. This decides finite ambiguity, whatever happens in its unreachable components. In the true table, if $u$ leads from $i$ to $j$ then $\size{M_v e_j}\le\size{M_{uv}e_i}$ for every $v$. Thus under the reachability promise finite ambiguity from $i$ also decides monoid finiteness. Without it compare fixed states $i,j$ with a system where only command $1$ at $j$ changes to $j\mapsto j+i$. All observations from $i$ coincide, yet only the first monoid is finite.

\emph{Arbitrary subsets and single states.}
The reference in Appendix~\ref{app:offset} has uniformly bounded counts from every state. Every alternative has unbounded counts from the address root, which we name $i$. The comparison argument of Theorem~\ref{thm:persist} gives the first lower bound. For the second, fix all offsets to one. From any one state, the first address visit, if any, is fixed by the query independently of the hidden pair. Its address and the next $d$ target bits following the launch bit specify the only pair that could change the total. A failed check cannot return. Thus each singleton test on the reference path separates at most one of $m^2$ alternatives, even with a full trace. Averaging as in Theorem~\ref{thm:access} requires at least $m^2/3$ tests.

\emph{Only the specified state.}
Take $m=n-1$ match states starting at $i$ and one fixed sink. Each correct bit of a hidden $m$-bit word advances and any mismatch goes to the sink. On the final match send the item to the sink in the reference and to both $i$ and the sink in the alternative. Matching prefixes and a first mismatch reach all states. Fix the reference with word $0^m$. Every reference trace from $i$ is constantly one. The alternative agrees unless the first $m$ bits spell its word, whose $t$ repetitions yield $1+t$ items. Thus $2^m/3$ tests are necessary. This pair of opposite verdicts also forces at least one query under any access rule for every $n\ge3$, covering the small cases above.

\subsection{Observing only the infinite verdict}\label{sec:oracle}
\begin{theorem}\label{thm:erasing}
In the setting of Theorem~\ref{thm:ip}, allow any number of zero columns or require exactly one. If an experiment chooses any population and infinite input and receives just the boundedness verdict, global agreement takes $2^{\Theta(nk\log(1+n/k))}$ experiments in either case, even with bounded error.
\end{theorem}
\begin{proof}
For $n<256$ the two systems in Appendix~\ref{sec:budget} already force a query. Otherwise compare $X=Y=0$ with the $(2^L-1)2^{L-1}$ odd pairs of Appendix~\ref{sec:ip}. Each nonzero $X$ pairs with half the $Y$ strings. Without a clock copy every run is bounded. Otherwise choose one occupied clock copy independently of the inputs. Boundedness requires infinitely many tests in its decoded stream, with all but finitely many intervals spelling the two strings correctly with odd parity. This tail identifies at most one alternative, even for mixed phases.

Fix the coins. The $q$ queries on the reference transcript distinguish at most $q$ alternatives. Averaging over coins, each alternative must be distinguished with probability at least $1/3$. For the upper bound enumerate the at most $D^{2n}$ tables. For each sensitive table ask about one pair of conflicting ultimately periodic runs from a common start (Appendix~\ref{sec:cost}). Reject agreement iff some pair disagrees.
\end{proof}

\section{A recovery algorithm for every population cap}\label{app:recovery-ub}
Fix $k$ and $1\le p\le n$. Larger caps allow all binary starts. Write $b=\lceil n/p\rceil$. Learning $b$ groups separately would pay for $\Theta(\log n)$ confirmations per group per row. Tests of bounded size also arise in sparse group testing~\cite{group}. There a pool reports the presence of a defective item. Here errors of opposite sign can cancel. Randomly regrouping the positions lets us certify a row in $O(\log n/\log(1+b))$ passes once all its predictions are correct. The key is that an isolated wrong prediction cannot cancel.

\paragraph{Settling a position.}
Use the observation basis, column lists and majority predictions of Section~\ref{sec:fast}. Write $D=\sum_{j=0}^k\binom nj$ and $K=\lceil 2n\log_2 D\rceil$. As before, start each extension with median trials until each list has a majority value. Now whenever we locate a wrong prediction, learn the true value at that position, keep exactly its columns and set its weight to zero for this row. Correct predictions never change. Filter the remaining lists on completing the row.

For a list of size $s$, assign its distinct values $v$ consecutive intervals of lengths $s_v/s$ in $[0,1)$ in increasing order, where $s_v$ is the multiplicity. Each interval contains a dyadic subinterval of length greater than $s_v/(4s)$. Take the largest dyadic length at most $s_v/(2s)$ and round the left endpoint up to a multiple of that length. These subintervals give an ordered prefix code. Each fork is a singleton comparison separating two ranges of values. Hence value $v$ costs at most $\log_2(s/s_v)+2$ comparisons. Each correction shrinks a list by more than half, so there are at most $K$ corrections and these searches cost at most $3K$ comparisons.

\paragraph{Bringing the weights down.}
While the largest $p$ weights sum to at least $1/2$, take their shortest decreasing-order prefix summing to at least $1/2$. Its weight is at most one. Use the two independent subset trials from Section~\ref{sec:fast}. On two matches halve the weights in this prefix. Otherwise use the weighted prefix search to locate a mistake and settle it as above. Every trial uses at most $p$ items. Once this phase ends, every group of at most $p$ positions has weight below $1/2$. Subsequent corrections only decrease weights.

Analyze an ideal run that never accepts a wrong row. The log-size charges still telescope to at most $K$. Each initial dissent fraction $\eta_i$ is covered by the charge at correction or row completion. Hence the two-trial phase uses at most $4K$ halving rounds and $K$ correcting rounds over all extensions. Searching for wrong positions, including in the passes below, costs $O(K)$ trials in expectation. Indeed the base lengths $\lceil\log_2(1/e_i)\rceil$ sum to at most $2K$ over corrections. Each further bit is charged to a halving of a wrong position. The antichain bound in Section~\ref{sec:fast} gives at most one such halving in conditional expectation per two-trial round.

\paragraph{One pass.}
Permute all $n$ positions uniformly at random and cut the permutation into $b$ groups of size $p$ except possibly the last. In each group test both the full sum and the sum on a random subset with independent fair inclusion bits. If either disagrees with its prediction, pick a mismatching subset, locate one mistake by weighted prefix search and settle it. Omit positions of weight zero from the search since their contributions are known. Groups are disjoint, so corrections in one group do not affect the other tests. A pass costs at most $4b$ comparisons apart from searches. Use independent randomness in every pass.

\paragraph{Progress and certification.}
Condition on the history up to a pass with $t>0$ errors. Put $h=\lfloor b^{1/4}\rfloor$. Any fixed $\min(t,h)$ of these errors are assigned to distinct groups except with probability at most
\[
 \binom{h}{2}\frac{p-1}{n-1}\le b^{-1/2}.
\]
For $b>1$ use $(p-1)/(n-1)\le p/n<1/(b-1)$ and $\binom h2\le\sqrt b/2$. For $h=1$ the collision probability is zero. Hence distinct groups occur with probability at least $1/2$ for all $b$, since $h\ge2$ implies $b\ge16$.

If $t\le h$, distinct groups isolate every error. Each is then found by the full sum. As the number of errors never increases, each extension spends at most two passes in expectation with $1\le t\le h$. If $t>h$, at least $h$ groups contain errors on the distinct-groups event. Each detects a mistake with probability at least $1/2$ independently given the partition, by conditioning on all inclusion bits except one wrong position per group. Thus a pass with $t>h$ makes at least $h/4$ corrections in conditional expectation. Let $N_T$ count such passes among the first $T$, counting none after termination. Their occurrence is known before each draw, so expected corrections satisfy $K\ge\mathbb E[\text{corrections through }T]\ge(h/4)\mathbb E N_T$. Monotone convergence gives at most $4K/h$ such passes in expectation and almost sure termination.

In either case a wrong pass makes no correction with probability at most
\[
 \delta=\min\{1/2,\,b^{-1/2}+2^{-h}\}.
\]
The first bound uses any group containing a mistake. For the second, charge collisions among the selected errors their full probability and condition on distinct groups otherwise. The actual learner accepts a row after
\[
 r=\left\lceil\frac{\log_2(6(K+2n))}{\log_2(1/\delta)}\right\rceil
   =O_k\!\left(\frac{\log n}{\log(1+b)}\right)
\]
consecutive passes without a correction. Indeed $2^{-h}\le1/(h+1)\le b^{-1/4}$, so $\delta\le 2b^{-1/4}\le b^{-1/8}$ for $b\ge256$ and $\delta\le1/2$ otherwise. The ideal run uses $r$ confirming passes on a correct row and keeps testing a wrong one until a correction. For a false acceptance, the first $r$ consecutive misses must start at the first pass of a row or just after a correcting pass. Let $A_j$ mean opportunity $j$ occurs on a wrong row. Conditioning at each such start, the probability of premature acceptance is at most $\sum_{j=1}^{2n+K}\Pr(A_j)\delta^r\le1/6$.

\paragraph{Worst-case budget.}
For each fixed input the ideal expected query count is at most
\[
 O\bigl(K+b(K/h+n+nr)\bigr)
     =O_k\!\left(\frac{nb\log n}{\log(1+b)}\right),
\]
since $K=O_k(n\log n)$ and $\log(1+b)=O(h)$. The first term can be bounded by $40K$ comparisons (medians $2K$, two-trial rounds $20K$, location $14K$, value searches $3K$). Cap comparisons at $6[40K+4b(4K/h+4n+2nr)]$. Stop and return any table on overflow or inconsistency. Markov's inequality costs at most another $1/6$. Up to either failure both runs agree. This proves the bound using binary starts and words of length at most $n$.

\paragraph{Polynomial time for fixed $k$.}
For a worst-case bit bound use the following implementation. Replace
$\delta$ in the definition of $r$ by $1/2$ for $b<256$ and $b^{-1/8}$
otherwise. Both are upper bounds as shown above, and the least
sufficient $r$ can be found by integer comparisons after raising to
the eighth power. Double the comparison cap to $T$, reducing the
overflow probability to $1/12$. There are at most $T$ passes since
each tests a nonempty group. Generate each permutation by successive
uniform choices without replacement. For a choice among $s$ elements
draw $\lceil\log_2 s\rceil$ fair bits, repeating if the integer is
at least $s$. Abort after $\lceil\log_2(12nT)\rceil$ failed attempts
at a choice. Each attempt succeeds with probability at least $1/2$,
so coupling to exact sampling adds at most $1/12$ error over $nT$
choices. The total error is still at most $1/3$.

There are at most $2n$ extensions, with lists of size $D=O_k(n^k)$.
Value codes use $O(\log D)$ bits. Each two-trial round spends a
comparison or halves weights. Even consecutive empty draws cause
halvings, so for a deterministic time cap also abort after $4K$
halving rounds in total. The ideal run never exceeds this limit.
The denominator and elimination bounds of Appendix~\ref{app:costs}
then give polynomial time, including the cost of reading $p$.

\paragraph{Resources for the algorithms.}
Write $Q=nk\log(1+n/k)$ and $b=\lceil n/p\rceil$. The table lists
upper bounds for the tasks indicated. Time excludes the oracle's
execution and any subsequent decision on a recovered table.
For growing $k$, enumerating the $D\le2^n$ columns in
Theorem~\ref{thm:fast} takes $2^{O(n)}$ time in total, since the
number of trials and arithmetic bit lengths remain polynomial.
\begin{center}
\small
\setlength{\tabcolsep}{4pt}
\begin{tabular}{@{}lllll@{}}
\toprule
Task & Starts & Queries & Length & Time\\
\midrule
Recovery, any $k$ & Binary & $O(Q)$ & $n$ & $2^{O(n)}$\\
All types live, persistent decision & Binary & $O(n\log n)$ & $n$ & Polynomial\\
Recovery, fixed $k$ & Binary, $\le p$ items & $O_k(nb\log n/\log(1+b))$ & $n$ & Polynomial\\
Deterministic recovery, fixed $k$ & $\le p$ items & $O_k(n\log n+n^2/\log(p+1))$ & $n$ & $2^{O_k(n)}$\\
Counts from $i$, fixed $k$ & Only $e_i$ & $O(2^n)$ & $O(n^2)$ & $2^{O(n^2)}$\\
\bottomrule
\end{tabular}
\end{center}
The deterministic row allows additional time to read $p$. The
last row concerns recovery from the specified state under the
promises of Theorem~\ref{thm:access}. Appendix~\ref{app:reduction}
bounds the additional queries in an oracle reduction separately.

\section{A lower bound for recovery with a population cap}\label{app:recovery-lb}
Let $b=\lceil n/p\rceil$. Recovering all finite totals with error at most $1/3$ requires
\[
                  \Omega\!\left(\frac{nb\log n}{\log(1+b)}\right)
\]
threshold queries, already with at most two successors and either zero or exactly one deletion. For $p>n$ this follows from the unrestricted decision lower bounds. For $1\le p\le n$ we prove the claim even if each query returns all exact prefix totals. The systems below have only bounded runs. The argument concerns recovery alone.

\paragraph{One word tests one target.}
Use $m=2^d$ addresses and $m$ targets, the latter indexed by the $d$-bit words. A target is empty or holds an ordered pair $(u,v)$ of distinct addresses. For a valid table, no address belongs to two pairs. A paired address is labelled by its target and a sign, positive for $u$ and negative for $v$. Other addresses are neutral.

Here are the two binary commands. The first bit from an address is ignored. It sends a paired item to the checker for its target and sign, and an unpaired one to a neutral countdown of length $d$. A checker stores a sign and a nonempty remaining suffix. A match consumes its first bit, and a mismatch enters the neutral countdown for the number of bits left. A countdown consumes either bit and length zero denotes $C_0$. After these $d$ bits, the resulting type is $C_s$ with $s\in\{+,0,-\}$, where a mismatch or a neutral start gives $0$.

On either bit $C_s$ splits into two distinct types $A_s,B_s$. On the next bit each goes to a fixed sink $H$. Both also produce a second fixed sink $H'$ for sign $+$, only $A_0$ does so for sign $0$, and neither does so for sign $-$. Both sinks persist individually. The $m$ addresses, $2(2m-2)$ signed suffixes, $d$ positive countdown lengths, nine terminal types and two sinks use $5m+d+7$ states. Take the largest $d$ with $5m+d+8\le n$ for large $n$, so $m=\Theta(n)$. Pad with isolated fixed states, deleting one of them on one command if required.

Only address columns depend on the table, and no transition returns to an address. For a word of length at least $d+3$, let $j$ be the $d$ bits following its first bit. A single address gives one item through step $d+1$, two at step $d+2$, then respectively four, three or two according to its terminal sign. Thus a test with address multiplicities $c=(c_i)$, $\sum_i c_i\le p$, differs from the all-neutral trace only after step $d+2$, by
\[
             c_u-c_v\quad\text{if target }j\text{ holds }(u,v),
             \qquad 0\quad\text{if it is empty}.
\]
This includes arbitrary additional starts inside the construction, whose contributions are known. Shorter words reveal nothing. Conversely, the function of all finite totals determines every ordered pair by testing singleton addresses.

\paragraph{A stronger oracle.}
A query chooses $j,c$ and receives the ordered pair if present and $c_u\ne c_v$, or a null reply otherwise. This simulates the entire trace. Sample targets independently, each active with probability $\lambda=m^{-3/4}$ and then assigned a uniform ordered pair of distinct addresses. Given one active pair, each endpoint of another active pair hits it with probability $2/m$. A union bound gives overlap probability at most $4/m$. Thus the probability of any invalid table is at most $\binom m2\lambda^2(4/m)=o(1)$. Analyze the oracle on this product distribution \emph{without} conditioning on validity. Truncate the simulated learner at its query cap $q$ on all assignments, returning any answer on inconsistent paths. Decode its output using the predicted singleton totals at step $d+3$ for each target. Success on every valid table with probability at least $2/3$ would give exact recovery with probability at least $(2/3)(1-o(1))$ overall.

\paragraph{Indistinguishable addresses.}
Fix a deterministic oracle tree of depth at most $q$ and a transcript of positive probability. Given the transcript the target variables are still independent. Indeed the queries on this path are fixed, and consistency of each reply imposes a condition on only its own target. Let $q_j$ be the number of queries to target $j$. Give each address its signature, the vector of its $q_j$ multiplicities in these queries.

Pick a uniform address and let $S$ be its signature. Each coordinate has mean at most $\mu=p/m$. A nonnegative integer variable of mean at most $\mu$ has entropy in bits at most
\[
 g(\mu)=\log_2(1+\mu)+\mu\log_2(1+1/\mu).
\]
Indeed its entropy is at most its cross entropy against the geometric distribution of mean $\mu$, by concavity of the logarithm. Since $\mu=O(1/b)$ and $g$ is increasing, subadditivity gives $H(S)\le C q_j\log_2(1+b)/b$ for an absolute $C$. If $H(S)\le(\log_2 m)/8$, two independent uniform addresses have identical signatures with probability
\[
             \sum_s \Pr(S=s)^2 \ \ge\ 2^{-H(S)}\ \ge\ m^{-1/8}
\]
by Jensen's inequality. Conditioning on distinct addresses leaves collision probability $\rho_j\ge m^{-1/8}/2$ for large $m$.

If all replies for $j$ were null, the likeliest single assignment is empty. Its conditional error probability is $\lambda\rho_j/(1-\lambda+\lambda\rho_j)\ge\lambda\rho_j$, since precisely the active pairs of equal signature also give the null replies. This calculation uses the fixed transcript, without any independence assumption on adaptively chosen queries.

\paragraph{Recovering every target.}
Suppose $q\le c_0 mb\log_2 m/\log_2(1+b)$ for a sufficiently small absolute $c_0>0$. At least $3m/4$ targets have $q_j\le4q/m$, hence satisfy the entropy bound above. With probability $1-o(1)$ at most $m/4$ targets have ever returned a pair, since the expected number active is $m\lambda$. On every such transcript at least $m/2$ targets have only null replies and low signature entropy. Conditional independence bounds the probability of any exact assignment by
\[
            (1-\lambda m^{-1/8}/2)^{m/2}
              \le \exp(-m^{1/8}/4).
\]
Averaging over transcripts, then over any independent random coins, gives success $o(1)$, a contradiction.

\clearpage
\section{Transitions for the inner-product test}\label{app:clock-table}

Here is the full eight-letter system for Theorem~\ref{thm:ip}. Each row gives the children of one item. Every omitted case gives a single permanent failure $F$. The empty set deletes the item. For a data letter $c\in \mathcal D=\{00,01,10,11\}$, write $c_b$ for its bit on track $b\in\{1,2\}$.

The parser $P_{j,p}$ expects position $j$ of the row $a\,!\,(zD^d)^s$ and stores parity $p$. Let $A_j$ be the set of letters allowed there, numbering positions from zero. Write $j^+=(j+1)\bmod(2+s(d+1))$ and $p'=p\oplus[c=11]$. A checker $Q^b_v$ still needs to read the nonempty bit string $v$ on track $b$.

\begin{center}
\small
\renewcommand{\arraystretch}{1.10}
\begin{tabular}{@{}lll@{}}
\toprule
Item & Input $c$ and condition & Children\\
\midrule
$\mathsf{Clk}$ & $\#$ & $\mathsf{Clk}+T$\\
$\mathsf{Clk}$ & $c\ne\#$ & $\mathsf{Clk}+G$\\
$G$ & $\#$ & $\varnothing$\\
$G$ & $c\ne\#$ & $G$\\
$F$ & any & $F$\\
$T$ & $!$ & $C_0+P_{0,0}$\\
\midrule
$P_{j,p}$ & $c\in A_j$ & $P_{j^+,p'}$\\
$P_{0,1}$ & $\#$ & $G$\\
$C_{i-1}$ & $a$, $1\le i\le m$ & $C_i+L_i$\\
$C_m$ & $\#$ & $G$\\
$C_i$ & $c\notin\{a,\#\}$, $0\le i\le m$ & $C_i$\\
\midrule
$L_i$ & $!$ & $\sum_{h=1}^s (W^1_{h,X_{ih}}+W^2_{h,Y_{ih}})$\\
$W^b_{h,v}$ & $c\in \mathcal D$ & $W^b_{h,v}$\\
$W^b_{h,v}$ & $z$, $h>1$ & $W^b_{h-1,v}$\\
$W^b_{1,v}$ & $z$ & $Q^b_v$\\
$Q^b_{\beta v}$ & $c\in \mathcal D$, $c_b=\beta$, $v\ne\epsilon$ & $Q^b_v$\\
$Q^b_{\beta}$ & $c\in \mathcal D$, $c_b=\beta$ & $G$\\
\bottomrule
\end{tabular}
\end{center}

\paragraph{Where an invalid interval fails.}
The batch starts at $T$ just after $\#$. $T$ and each $L_i$ require $!$ immediately. In particular, consecutive tests leave a failure. The parser rejects a misplaced letter and accepts the next $\#$ only at a row boundary with odd parity. The counter rejects the $(m+1)$st $a$ or a closing $\#$ before the $m$th $a$. On a correctly formatted row, waiter $h$ starts its checker just after the $h$th $z$. An unfinished waiter rejects $a,!$ and $\#$. A checker rejects every nondata letter and every wrong bit on its track. Thus a failed batch leaves $F$ no later than the closing test.

\paragraph{Different decoding phases.}
In the binary encoding each initial item completes its first triple in one, two or three steps. Its descendants then share a phase. A clock with infinitely many decoded tests can discard the partial interval before its first test when counting failures. With finitely many tests, the clock eventually produces $G$ at every decoded step. Neither argument needs the phases of different clocks to coincide.

\clearpage
\section{Computational checks}\label{sec:evidence}
\paragraph{The all-live lower bound.}
The script \texttt{anc/live\_lower.py} instantiates both matrices,
including the unused checker states, at $a=1,2,3$. It checks liveness
and the unary cycle condition in 87 tables. The separate script
\texttt{anc/live\_sync.py} tests the timing argument from internal
states as well as leaves. Across 2,382 direct offers it checks 553,482
single-type entries. It also tests 133 offers reached via an initial
return. At $a=1$, \texttt{anc/live\_records.py} checks~\eqref{eq:live-noise}
on all 24 permutations and 16 digit arrays jointly, for every valid
direct offer up to its final $1$ (19,968 rows). It also decodes prefix
records on 240 sample paths. The counting argument establishes the
asymptotic bound.

\paragraph{Capped recovery.}
For Appendix~\ref{app:recovery-ub} we enumerated masks for $44{,}215$ pairs of ordered signed error rows and caps. These checks concern detection and one correction, independent of its search cost. For Appendix~\ref{app:recovery-lb}, all $396$ tables at depths one and two with zero or one deletion passed $49{,}652$ singleton row checks and $3{,}128$ mixed traces, including $680$ exact cancellations. A separate small prior gave $233$ checks of the conditional error after null replies.

\paragraph{Finite checks.}
For Corollary~\ref{cor:classical}, we checked $510$ fully reachable locks on $87{,}380$ inputs of the corresponding lock length. The address root reached a productive cycle in all $1{,}024$ alternatives with unit offsets. Additional tests perturb every offset separately, exercise the first forced zero and check selected mixed starts in the binary encodings.

For Theorem~\ref{thm:persist}, we tested all $1{,}024$ address--word pairs at $m=32$ on $351$ types. We checked $6{,}144$ rows of totals over all single starts, including internal states, varying the offsets. Other tests cover repeated returns, malformed inputs and starts inside the checkers.

For the persistent variant in Corollary~\ref{cor:paths}, support search agreed with the inner product on $884$ pairs. We verified~\eqref{eq:separate} for all words on $77$ of these, including $28$ after coding. For Theorem~\ref{thm:access}, we checked $124$ fixed-start alternatives on $21{,}700$ word tests and verified the exact-value Hankel learner by row closure on $546$ table--start pairs. The graph test agreed with support search on $118{,}274$ systems (two types, column sums one or two, or three types, nonempty binary columns). The reductions of Section~\ref{sec:cost} were checked on all $4{,}096$ ordered pairs of two-state binary automata. A row-space calculation verified~\eqref{eq:roots} for all words in $390$ systems. The injection in~\eqref{eq:potential} passed checks on $199{,}865$ tuples from $9{,}744$ list histories. We checked the persistent construction of Proposition~\ref{prop:three} on all $342$ systems with $d=1,2$.

For Theorem~\ref{thm:ip}, exhaustive search of reachable batch supports agreed with the inner-product bit on $884$ input pairs. Of these, $411$ admitted a successful interval. Exact row closure verified~\eqref{eq:separate} for all finite words on $77$ pairs, including $28$ also checked after binary coding. We tested the median protocol on $14{,}400$ pairs of score lists including ties. We checked~\eqref{eq:pad} by exact row closure on $422$ completed tables. For Theorem~\ref{thm:erasing} we checked $4{,}880$ model--interval pairs and $812$ choices of repeated proposal and clock prefix. Each decoded stream accepted at most one hidden pair in its family. These checks do not establish the asymptotic bounds.

\paragraph{The randomized algorithm in practice.}
We tested all $256$ tables at $n=k=2$ with eight seeds each and sampled larger tables up to $n=32$. Table~\ref{tab:fast} counts an abort or any disagreement of finite totals as an error. We checked equivalence by row closure. Of $4{,}736$ runs, $29$ failed, all at $n\le9$. Repeated runs on the same tables do not estimate worst-case error.

\begin{table}[ht]
\centering
\caption{Runs of the algorithm of Theorem~\ref{thm:fast}. Nonempty columns are uniform among those with at most $k$ ones. For $n\ge3$ the tables cycle through three cases with zero, one and $\lfloor n/2\rfloor+1$ columns erased.}
\label{tab:fast}
\smallskip\small
\begin{tabular}{@{}lrrrrrrrrr@{}}
\toprule
$(n,k)$ & $(2,2)$ & $(3,2)$ & $(3,3)$ & $(5,2)$ & $(7,3)$ & $(9,2)$ & $(16,2)$ & $(22,2)$ & $(32,2)$\\
\midrule
Runs & 2,048 & 1,260 & 720 & 240 & 160 & 180 & 80 & 32 & 16\\
Incorrect & 0 & 8 & 16 & 4 & 0 & 1 & 0 & 0 & 0\\
Most comparisons & 14 & 62 & 79 & 203 & 352 & 486 & 1,142 & 1,627 & 2,616\\
\bottomrule
\end{tabular}
\end{table}

\paragraph{Machine-checked scope.} Lean checks both directions of the graph characterization (\texttt{Fate.graph\_iff}). No claim of formal verification extends to the Python code or the complexity and query bounds.

\section*{AI methodology and reproducibility}

Run \texttt{python3 -B anc/check.py} (Python 3.9+) and \texttt{lean anc/Fate.lean} (Lean 4.24.0). Both use only standard libraries. Run the four \texttt{anc/live\_*.py} scripts separately with Python for the reduction tests. Export Table~\ref{tab:fast} trials with \texttt{python3 -B anc/efficient.py -{}-csv trials.csv}.

Generative AI tools developed the algorithms and proofs, searched the literature, implemented tests, and drafted and reviewed the manuscript. The proofs have not undergone independent human verification.

\end{document}